\documentclass{optica-article}

\journal{opticajournal} 

\articletype{Research Article}

\usepackage{lineno}
\usepackage{float}
\allowdisplaybreaks

\begin{document}

\title{A surface integral equation approach for nanophotonic structures in layered media}

\author{Parmenion S.~Mavrikakis,\authormark{1,*} and Olivier J.~F.~Martin\authormark{1}}

\address{\authormark{1}Nanophotonics and Metrology Laboratory (NAM), École Polytechnique Fédérale de Lausanne (EPFL), 1015 Lausanne, Switzerland}

\email{\authormark{*}parmenion.mavrikakis@epfl.ch} 


\begin{abstract*} 
The computational modeling of nanophotonic structures embedded in complex, stratified backgrounds is essential for modern optical technologies. In this study, we present a robust surface integral equation (SIE) framework to rigorously simulate light scattering by arbitrary, penetrable nanostructures situated within layered media. A matrix-friendly approach is used to discretize the equations, and the Poggio-Miller-Chang-Harrington-Wu-Tsai (PMCHWT) formulation is considered alongside Rao-Wilton-Glisson (RWG) basis functions. To model these layered environments efficiently and ensure numerical stability even when scatterers straddle planar interfaces, we combine robust contour integration techniques and an accelerated tabulation-interpolation scheme for evaluating Sommerfeld integrals. The capabilities and versatility of this implementation are carefully assessed using applications that illustrate the accuracy of our approach across different experimentally-relevant domains of modern optics.
\end{abstract*}

\section{Introduction} \label{sec:introduction}

Nanophotonic structures are foundational to the development and operation of modern optical technologies~\cite{Kottmann2000, Ekinci2008, Devilez2010, Darvill2013, Yang2014, Monticone2017, Bontempi2017, Tzarouchis2018, Sun2018, Sun2019, Ray2020, Ray2021, Kruk2022, Riccardi2023}. The accurate computational modeling of these systems is essential~\cite{Song1998FISC, Kern2009, Gallinet2010, Hohenester2012, Raziman2015, Sideris2019, Garza2022, Mavrikakis2025}, particularly when dealing with penetrable scatterers embedded in complex, stratified backgrounds. While volume discretization approaches such as the discrete dipole approximation (DDA)~\cite{Purcell1973, Draine1988, Martin1998}, the finite-difference time-domain (FDTD) method~\cite{Zivanovic1991, Taflove1995, Yee1997, Kunz2018}, and the finite element method (FEM)~\cite{JinFEM, Silvester_Ferrari_1996, Ntokos2023} are widely applied in the field, they require the meshing of the entire computational domain alongside the implementation of artificial boundary conditions.

Conversely, the surface integral equation (SIE) method offers a highly efficient computational alternative~\cite{Chew_2008, Mavrikakis_ACES_2025}. SIE techniques fundamentally reduce the dimensionality of the scattering problem by restricting the required discretization strictly to the boundaries of the scattering bodies. Furthermore, this method inherently satisfies the Sommerfeld radiation condition, which bypasses the need for absorbing boundary conditions and allows for precise far-field and near-field computations, irrespective of the background complexity.

Despite these inherent advantages, formulating the SIE method for layered environments is mathematically and computationally demanding. Modeling these environments requires the evaluation of a specialized dyadic Green's tensor that rigorously accounts for all reflection and transmission effects at the planar interfaces between discrete layers~\cite{Mavrikakis_2026_ACES}. This process relies heavily on Sommerfeld integral representations, which are computationally expensive due to their highly oscillatory behavior and susceptibility to numerical singularities~\cite{Paulus2000}. Additionally, modern nanofabrication frequently produces structures that directly intersect these planar interfaces; modeling such geometries requires extreme care in evaluating integral operators to preserve field continuity and ensure numerical stability~\cite{Chen2012}.

To address these challenges, we present a robust SIE framework designed for the rigorous simulation of light scattering by arbitrary, penetrable nanostructures situated within stratified media. The proposed methodology employs the PMCHWT formulation, which guarantees stable and accurate solutions unaffected by internal resonances~\cite{Mavrikakis_ACES_2025}. By adopting a matrix-friendly formulation~\cite{Chew2006}, the generated expressions are ideally suited for domain discretization utilizing RWG basis functions~\cite{RWG}. The layered background contributions are evaluated via Sommerfeld integrals using robust contour integration techniques. To ensure computational efficiency and numerical stability, particularly when scatterers straddle layer interfaces, the implementation incorporates half-RWG interactions alongside an accelerated tabulation-interpolation scheme. All computations in this work are performed using our custom open-source solver HELIOS~\cite{Helios}.

The remainder of this paper is organized as follows. Section~\ref{sec:formulation} presents the matrix-friendly formulation for layered media in detail, while Section~\ref{sec:num_imp} delves into the numerical implementation, singularity handling, and acceleration strategies. Finally, Section~\ref{sec:examples} demonstrates the capabilities and versatility of the solver through the analysis of applications that illustrate the utilization of our approach in different domains of modern optics.

\section{Formulation} \label{sec:formulation}

In general, the dyadic Green's tensor constitutes the fundamental building block of an SIE formulation. When the environment is composed of multiple planar layers, the Green's tensor must account for the reflections and transmissions that occur at every interface.
\begin{figure}[htbp]
\centering\includegraphics[width=0.5\columnwidth]{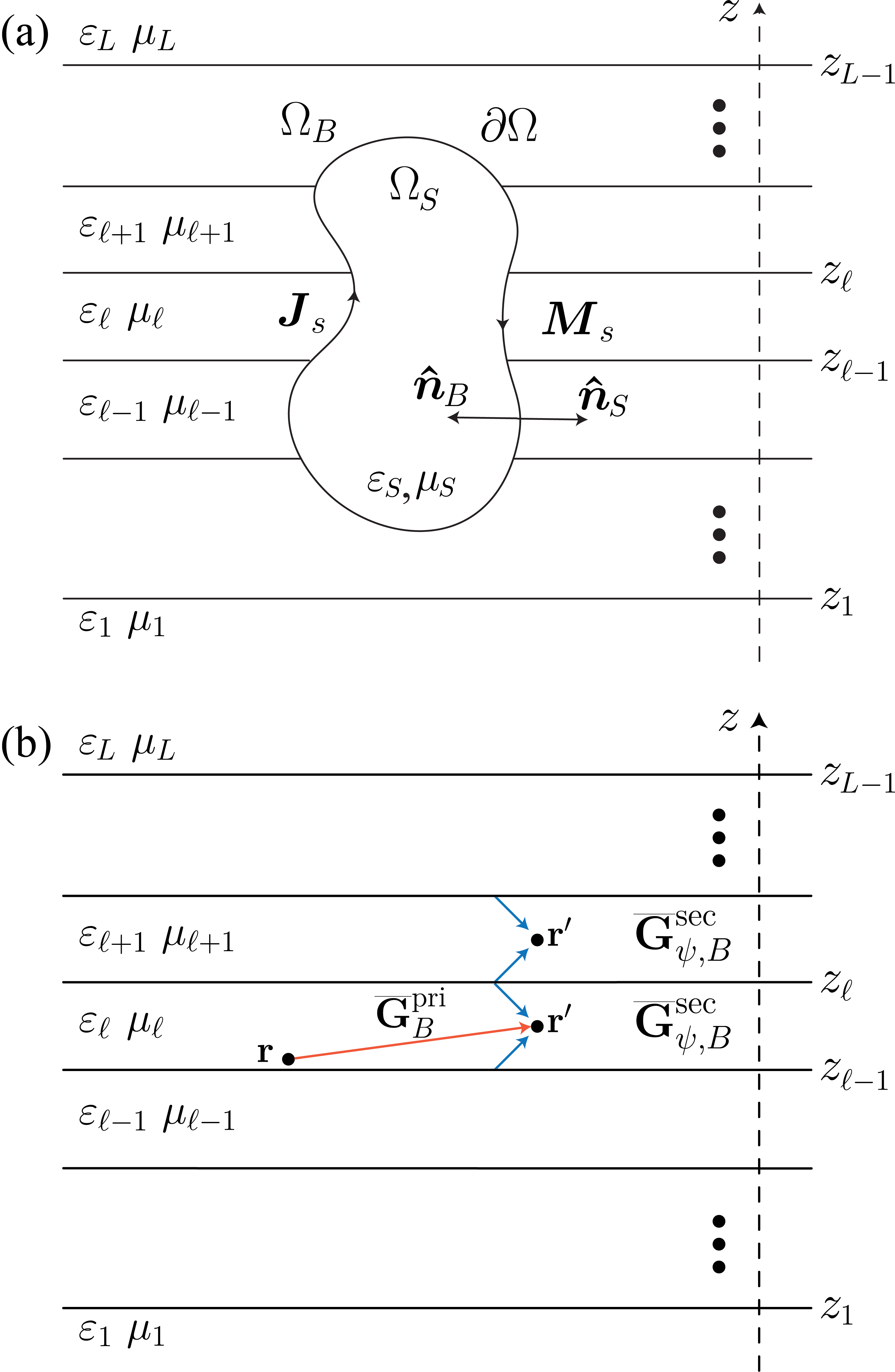}
\caption{Schematic of a homogeneous scattering object with relative permittivity $\varepsilon_S$ and relative permeability $\mu_S$ in a stratified medium. (a) The geometric layout used for the scattering analysis. (b) Visual representation of the dyadic Green's tensor contributions, separated into primary (orange) and secondary (blue) terms.}
\label{fig:domains_layered}
\end{figure}
Consider the configuration illustrated in Fig.~\ref{fig:domains_layered}(a), where a homogeneous scatterer with volume $\Omega_S$ is situated within a stratified background $\Omega_B$ (although Fig.~\ref{fig:domains_layered}(a) shows a single scatterer, the technique can handle an arbitrary number of scatterers). In this case, the dyadic Green's tensor associated with the background can be decomposed into two contributions \cite{Chen2012},
\begin{equation}
    \overline{\mathbf{G}}_{\psi,B}(\mathbf{r},\mathbf{r}^{\prime}) = \overline{\mathbf{G}}^{\mathrm{pri}}_{\psi,B}(\mathbf{r},\mathbf{r}^{\prime}) + \overline{\mathbf{G}}^{\mathrm{sec}}_{\psi,B}(\mathbf{r},\mathbf{r}^{\prime}) \,,
    \label{eq:dyadic_G_layered}
\end{equation}
where $\overline{\mathbf{G}}^{\mathrm{pri}}_{\psi,B}(\mathbf{r},\mathbf{r}^{\prime})$ and $\overline{\mathbf{G}}^{\mathrm{sec}}_{\psi,B}(\mathbf{r},\mathbf{r}^{\prime})$ denote the primary and secondary components, respectively. The source and observation points are written as $\mathbf{r}^{\prime}$ and $\mathbf{r}$. Throughout this work, time-harmonic fields with $e^{-j \omega t}$ time dependence are considered. Additionally, the parameter $\psi$ specifies the field type, with $\psi=E$ corresponding to electric fields and $\psi=H$ to magnetic fields. The primary contribution describes propagation within a homogeneous medium, whereas the secondary contribution captures the effects of the stratified structure, i.e.~the multiple reflections and transmissions required to enforce boundary conditions at the interfaces. Throughout this work, the source and observation points are assumed to lie in layers indexed by $m$ and $n$, respectively. For clarity, only the electric field formulation is presented, since its magnetic counterpart follows directly from electromagnetic duality~\cite{Chew_1995}.

The primary Green's tensor takes the form
\begin{equation}
    \overline{\mathbf{G}}^{\mathrm{pri}}_B\left(\mathbf{r}, \mathbf{r}^{\prime}\right) = \overline{\mathbf{G}}^{\mathrm{pri}}_{E,B}(\mathbf{r},\mathbf{r}^{\prime}) = \overline{\mathbf{G}}^{\mathrm{pri}}_{H,B}(\mathbf{r},\mathbf{r}^{\prime}) = \left(\overline{\mathbf{1}}+\frac{\nabla \nabla}{k_m^{2}}\right)\frac{e^{j k_m \left|\mathbf{r}-\mathbf{r^{\prime}}\right|}}{4\pi \left|\mathbf{r}-\mathbf{r^{\prime}}\right|} \,,
    \label{eq:dyadic_G_primary}
\end{equation} 
where $k_m$ is the wavenumber of the source layer. This term is identical to the Green's tensor of a homogeneous medium with the same material properties as layer $m$~\cite{Martin1998}, and it contributes only when both source and observation points belong to the same layer ($m=n$), as illustrated in Fig.~\ref{fig:domains_layered}(b).

The secondary component can be separated into transverse electric (TE) and transverse magnetic (TM) contributions \cite{Chew2006}, yielding
\begin{equation}
    \overline{\mathbf{G}}^{\mathrm{sec}}_{E,B}\left(\mathbf{r}, \mathbf{r}^{\prime}\right) =  \overline{\mathbf{G}}^\mathrm{TE}_{E,B}\left(\mathbf{r}, \mathbf{r}^{\prime}\right) + \frac{1}{k_{nm}^2} \overline{\mathbf{G}}^\mathrm{TM}_{E,B}\left(\mathbf{r}, \mathbf{r}^{\prime}\right) \,,
    \label{eq:dyadic_G_secondary}
\end{equation}
with $k_{nm}^{2}=\omega^{2}\varepsilon_n\mu_m$. The individual TE and TM dyadic tensors are expressed as
\begin{align}
    \overline{\mathbf{G}}^{\mathrm{TE}}_{E,B}\left(\mathbf{r}, \mathbf{r}^{\prime}\right) & =(\nabla \times \hat{\mathbf{z}})\left(\nabla^{\prime} \times \hat{\mathbf{z}}\right) g_B^{\mathrm{TE}}\left(\mathbf{r}, \mathbf{r}^{\prime}\right)\,, 
    \label{eq:dyadic_G_TE} \\
    \overline{\mathbf{G}}^{\mathrm{TM}}_{E,B}\left(\mathbf{r}, \mathbf{r}^{\prime}\right) & =(\nabla \times \nabla \times \hat{\mathbf{z}})\left(\nabla^{\prime} \times \nabla^{\prime} \times \hat{\mathbf{z}}\right) g_B^{\mathrm{TM}}\left(\mathbf{r}, \mathbf{r}^{\prime}\right) \,.
    \label{eq:dyadic_G_TM}
\end{align}
This decomposition simplifies the analysis by isolating the two primary polarization mechanisms governing wave propagation in layered media.

The scalar Green's functions appearing in the TE and TM terms can be represented through Sommerfeld integrals \cite{Chew2006},
\begin{equation}
    g_B^{\nu}\left(\mathbf{r}, \mathbf{r}^{\prime}\right) = \frac{j}{4 \pi} \int_0^{+\infty} \frac{d k_\rho}{k_{m z} k_\rho} J_0\left(k_\rho \rho\right) F_B^{\nu}\left(k_\rho, z, z^{\prime}\right)\,,
    \label{eq:scalar_g_TE_TM}
\end{equation}
where $\nu \in \{\mathrm{TE}, \mathrm{TM}\}$. Here, $k_\rho$ denotes the transverse wavenumber (which is conserved through all the layers), $k_{mz} = (k_m^2 - k_\rho^2)^{1/2}$ is the vertical wavenumber within layer $m$, and $\rho$ represents the transverse distance between source and observation points. The quantity $F_B^{\nu}(k_\rho, z, z^{\prime})$ is the propagation factor~\cite{Chew_1995}, which incorporates all reflection and transmission processes associated with the layered structure. In practice, it is obtained through a transfer matrix approach \cite{Hohenester_book}. Nevertheless, the factor $k_\rho^{-1}$ appearing in Eq.~\eqref{eq:scalar_g_TE_TM} introduces a singular behavior in the limit $k_\rho \rightarrow 0$. This issue is addressed following the procedure described in~\cite{Chew_2008}, which will be presented briefly in Section~\ref{sec:num_imp} for completeness. The singularities associated with the primary contribution are handled independently using the semi-analytical strategy employed for homogeneous environments~\cite{Hanninen2006}.

To construct the final linear system, the matrix-friendly approach \cite{Chen2012, Chew2006, Chew_2008, Chen2012a} is employed by embedding the Green's tensor decomposition from Eq.~\eqref{eq:dyadic_G_secondary} directly into the PMCHWT framework. By utilizing partial integration, derivative operators are moved from the Green's functions onto the RWG basis and test functions wherever practical, which greatly simplifies the subsequent numerical evaluation. For several penetrable scattering objects located in a layered background, the final system is given by 
\begin{equation}
    \begin{split}
    \left(
    \left[
    \begin{array}{cc}
    \mathbf{D}_{B}^{\mathrm{pri}} + \mathbf{D}_{E,B}^{\mathrm{sec}} & 
    \mathbf{K}_{B}^{\mathrm{pri}} + \mathbf{K}_{E,B}^{\mathrm{sec}} \\
    -\mathbf{K}_{B}^{\mathrm{pri}} - \mathbf{K}_{H,B}^{\mathrm{sec}} & 
    \mathbf{D}_{B}^{\mathrm{pri}} + \mathbf{D}_{H,B}^{\mathrm{sec}}
    \end{array}
    \right] + \sum_{i,\, i\neq B}
    \left[
    \begin{array}{cc}
    \mu_i \mathbf{D}_i & \mathbf{K}_i \\
    -\mathbf{K}_i & \varepsilon_i \mathbf{D}_i
    \end{array}
    \right]
    \right) \cdot
    \left[
    \begin{array}{c}
    \boldsymbol{\alpha} \\
    \boldsymbol{\beta}
    \end{array}
    \right]
    = \sum_i
    \left[
    \begin{array}{l}
    \mathbf{q}_i^E \\
    \mathbf{q}_i^H
    \end{array}
    \right] \,,
    \end{split}
    \label{eq:TPMCHWT_layered}
\end{equation}
where the first matrix represents domain $\Omega_B$ while the summation contains the homogeneous domain of each scatterer. The corresponding elements can be written as
\begin{align}
    (D_B^{\mathrm{pri}})_{\xi_1\xi_2} &= j \omega \mu_{m} \int_{\partial \Omega_B} \mathrm{~d} S \mathbf{f}_{\xi_1,B}(\mathbf{r}) \, \cdot \int_{\partial \Omega_B} \mathrm{~d} S^{\prime} \overline{\mathbf{G}}_B^{\mathrm{pri}}\left(\mathbf{r}, \mathbf{r}^{\prime}\right) \cdot \mathbf{f}_{\xi_2,B}\left(\mathbf{r}^{\prime}\right) \label{eq:Dmn_pri} \,, \\
    (K_B^{\mathrm{pri}})_{\xi_1\xi_2} &= \int_{\partial \Omega_B} \mathrm{~d} S \mathbf{f}_{\xi_1,B}(\mathbf{r}) \, \cdot \int_{\partial \Omega_B} \mathrm{~d} S^{\prime}\left[\nabla^{\prime} \times \overline{\mathbf{G}}_B^{\mathrm{pri}}\left(\mathbf{r}, \mathbf{r}^{\prime}\right)\right] \cdot \mathbf{f}_{\xi_2,B}\left(\mathbf{r}^{\prime}\right) \label{eq:Kmn_pri} \,, \\
    (D_{E,B}^{\mathrm{sec}})_{\xi_1\xi_2} &= j \omega \mu_{m}
    \left\{
    \left \langle \nabla \cdot \mathbf{f}_{\xi_1,B}(\mathbf{r}) \left |\, k_{n m}^{-2} \partial_z \partial_{z^{\prime}} g_B^{\mathrm{TM}}\left(\mathbf{r}, \mathbf{r}^{\prime}\right)-g_B^{\mathrm{TE}}\left(\mathbf{r}, \mathbf{r}^{\prime}\right) \,\right| \nabla^{\prime} \cdot \mathbf{f}_{\xi_2,B} \left(\mathbf{r}^{\prime}\right) \right \rangle \right. \nonumber \\
    &\hspace{1cm}- \left \langle \hat{\mathbf{z}} \cdot \mathbf{f}_{\xi_1,B}(\mathbf{r}) \left|\, \mu_n \mu_m^{-1} \partial_{z^{\prime}} g_B^{\mathrm{TM}}\left(\mathbf{r}, \mathbf{r}^{\prime}\right) + \partial_z g_B^{\mathrm{TE}}\left(\mathbf{r}, \mathbf{r}^{\prime}\right) \,\right| \nabla^{\prime} \cdot \mathbf{f}_{\xi_2,B}\left(\mathbf{r}^{\prime}\right) \right \rangle \nonumber \\
    &\hspace{1cm}- \left \langle \nabla \cdot \mathbf{f}_{\xi_1,B}(\mathbf{r}) \left|\, \varepsilon_m \varepsilon_n^{-1} \partial_z g_B^{\mathrm{TM}}\left(\mathbf{r}, \mathbf{r}^{\prime}\right) + \partial_{z^{\prime}} g_B^{\mathrm{TE}}\left(\mathbf{r}, \mathbf{r}^{\prime}\right) \,\right| \hat{\mathbf{z}} \cdot \mathbf{f}_{\xi_2,B}\left(\mathbf{r}^{\prime}\right) \right \rangle \nonumber \\
    &\hspace{1cm}+ \left \langle \hat{\mathbf{z}} \cdot \mathbf{f}_{\xi_1,B}(\mathbf{r}) \left|\, k_{m n}^2 g_B^{\mathrm{TM}}\left(\mathbf{r}, \mathbf{r}^{\prime}\right)-\partial_z \partial_{z^{\prime}} g_B^{\mathrm{TE}}\left(\mathbf{r}, \mathbf{r}^{\prime}\right) \,\right| \hat{\mathbf{z}} \cdot \mathbf{f}_{\xi_2,B}\left(\mathbf{r}^{\prime}\right) \right \rangle \nonumber \\
    &\hspace{1cm}+ \left \langle \hat{\mathbf{x}} \cdot \mathbf{f}_{\xi_1,B}(\mathbf{r}) \left|\, g_{B,s}^{\mathrm{TE}}\left(\mathbf{r}, \mathbf{r}^{\prime}\right) \,\right| \hat{\mathbf{x}} \cdot \mathbf{f}_{\xi_2,B}\left(\mathbf{r}^{\prime}\right) \right \rangle  \nonumber \\
    & \left.\hspace{1cm}+ \left \langle \hat{\mathbf{y}} \cdot \mathbf{f}_{\xi_1,B}(\mathbf{r}) \left|\, g_{B,s}^{\mathrm{TE}}\left(\mathbf{r}, \mathbf{r}^{\prime}\right) \,\right| \hat{\mathbf{y}} \cdot \mathbf{f}_{\xi_2,B}\left(\mathbf{r}^{\prime}\right) \right \rangle
    \right\}  \label{eq:Dmn_sec} \,, \\
    (K_{E,B}^{\mathrm{sec}})_{\xi_1\xi_2} &= 
    \left \langle \hat{\mathbf{z}} \cdot \mathbf{f}_{\xi_1,B}(\mathbf{r}) \left|\, k_{mn}^2 \partial_{\rho} g_B^{\mathrm{TM}}\left(\mathbf{r}, \mathbf{r}^{\prime}\right) \,\right| \hat{\mathbf{z}} \cdot\left[\mathbf{f}_{\xi_2,B}(\mathbf{r}^{\prime}) \times\left(\mathbf{r}-\mathbf{r}^{\prime}\right)\right] \rho^{-1} \right \rangle \nonumber \\
    &-\hspace{0.1cm} \left \langle \hat{\mathbf{z}} \cdot\left[\mathbf{f}_{\xi_1,B}(\mathbf{r}) \times\left(\mathbf{r}-\mathbf{r}^{\prime}\right)\right] \rho^{-1} \left |\, k_m^2 \partial_{\rho} g_B^{\mathrm{TE}}\left(\mathbf{r}, \mathbf{r}^{\prime}\right) \,\right| \hat{\mathbf{z}} \cdot \mathbf{f}_{\xi_2,B} \left(\mathbf{r}^{\prime}\right) \right \rangle \nonumber \\
    &+\hspace{0.1cm} \left \langle \hat{\mathbf{z}} \cdot\left[\mathbf{f}_{\xi_1,B}(\mathbf{r}) \times\left(\mathbf{r}-\mathbf{r}^{\prime}\right)\right] \rho^{-1} \left|\, \partial_{\rho} \partial_{z^\prime} g_B^{\mathrm{TE}}\left(\mathbf{r}, \mathbf{r}^{\prime}\right) \,\right| \nabla^{\prime} \cdot \mathbf{f}_{\xi_2,B}\left(\mathbf{r}^{\prime}\right) \right \rangle \nonumber \\
    &-\hspace{0.1cm} \left \langle \nabla \cdot \mathbf{f}_{\xi_1,B}(\mathbf{r}) \left|\, \varepsilon_m \varepsilon_n^{-1} \partial_{\rho} \partial_{z} g_B^{\mathrm{TM}}\left(\mathbf{r}, \mathbf{r}^{\prime}\right) \,\right| \hat{\mathbf{z}} \cdot\left[\mathbf{f}_{\xi_2,B}(\mathbf{r}^{\prime}) \times\left(\mathbf{r}-\mathbf{r}^{\prime}\right)\right] \rho^{-1} \right \rangle
    \label{eq:Kmn_sec} \\
    (D_i)_{\xi_1\xi_2} &= j \omega \int_{\partial \Omega_i} \mathrm{~d} S \mathbf{f}_{\xi_1,i}(\mathbf{r}) \cdot \int_{\partial \Omega_i} \mathrm{~d} S^{\prime} \overline{\mathbf{G}}_i\left(\mathbf{r}, \mathbf{r}^{\prime}\right) \cdot \mathbf{f}_{\xi_2,i}\left(\mathbf{r}^{\prime}\right) \label{eq:Dmn} \,, \\
    (K_i)_{\xi_1\xi_2} &= \int_{\partial \Omega_i} \mathrm{~d} S \mathbf{f}_{\xi_1,i}(\mathbf{r}) \cdot \int_{\partial \Omega_i} \mathrm{~d} S^{\prime}\left[\nabla^{\prime} \times \overline{\mathbf{G}}_i\left(\mathbf{r}, \mathbf{r}^{\prime}\right)\right] \cdot \mathbf{f}_{\xi_2,i}\left(\mathbf{r}^{\prime}\right) \label{eq:Kmn} \,, \\
    (q_{i}^E)_{\xi_1} &= \int_{\partial \Omega_i} \mathrm{~d} S \mathbf{f}_{\xi_1,i}(\mathbf{r}) \cdot \mathbf{E}_i^{\mathrm{inc}}(\mathbf{r}) \label{eq:Rem} \,, \\
    (q_{i}^H)_{\xi_1} &= \int_{\partial \Omega_i} \mathrm{~d} S \mathbf{f}_{\xi_1,i}(\mathbf{r}) \cdot \mathbf{H}_i^{\mathrm{inc}}(\mathbf{r}) \label{eq:Rmm} \,, \\
    \boldsymbol{\alpha} &= [\alpha_1 \quad ... \quad \alpha_{N_e}]^T \label{eq:alpha_l} \,, \\
    \boldsymbol{\beta} &= [\beta_1 \quad ... \quad \beta_{N_e}]^T \label{eq:beta_l} \,.    
\end{align}
where the following simplified notation is used
\begin{equation}
    \left \langle \Xi(\mathbf{r}) \left|\, \Phi(\mathbf{r}, \mathbf{r}^{\prime}) \,\right| \Psi(\mathbf{r}^{\prime}) \right \rangle = \int_{\partial \Omega_B}  \int_{\partial \Omega_B} \mathrm{~d} S \mathrm{~d} S^{\prime}\, \Xi(\mathbf{r}) \Phi(\mathbf{r}, \mathbf{r}^{\prime}) \Psi(\mathbf{r}^{\prime}) \,.
\end{equation}
More specifically, $\mathbf{f}_{\xi_1}(\mathbf{r})$ and $\mathbf{f}_{\xi_2}(\mathbf{r}^\prime)$ are the test and basis RWG functions, respectively, and $\overline{\mathbf{G}}_i\left(\mathbf{r}, \mathbf{r}^{\prime}\right)$ is the Green's tensor for each homogeneous domain $\Omega_{i} \neq \Omega_B$. The incident electric $\mathbf{E}_i^{\mathrm{inc}}(\mathbf{r})$ and magnetic $\mathbf{H}_i^{\mathrm{inc}}(\mathbf{r})$ fields are calculated with respect to the homogeneous and/or layered domain that they belong, while $\boldsymbol{\alpha}$ and $\boldsymbol{\beta}$ contain the expansion coefficients of the equivalent surface current densities $\mathbf{J}$ and $\mathbf{M}$ on the $N_e$ mesh edges. Finally, a detailed description of $g_{B,s}^{\mathrm{TE}}\left(\mathbf{r}, \mathbf{r}^{\prime}\right)$ can be found in~\cite{Chew_2008}.

\begin{figure}[htbp]
\centering\includegraphics[width=0.4\columnwidth]{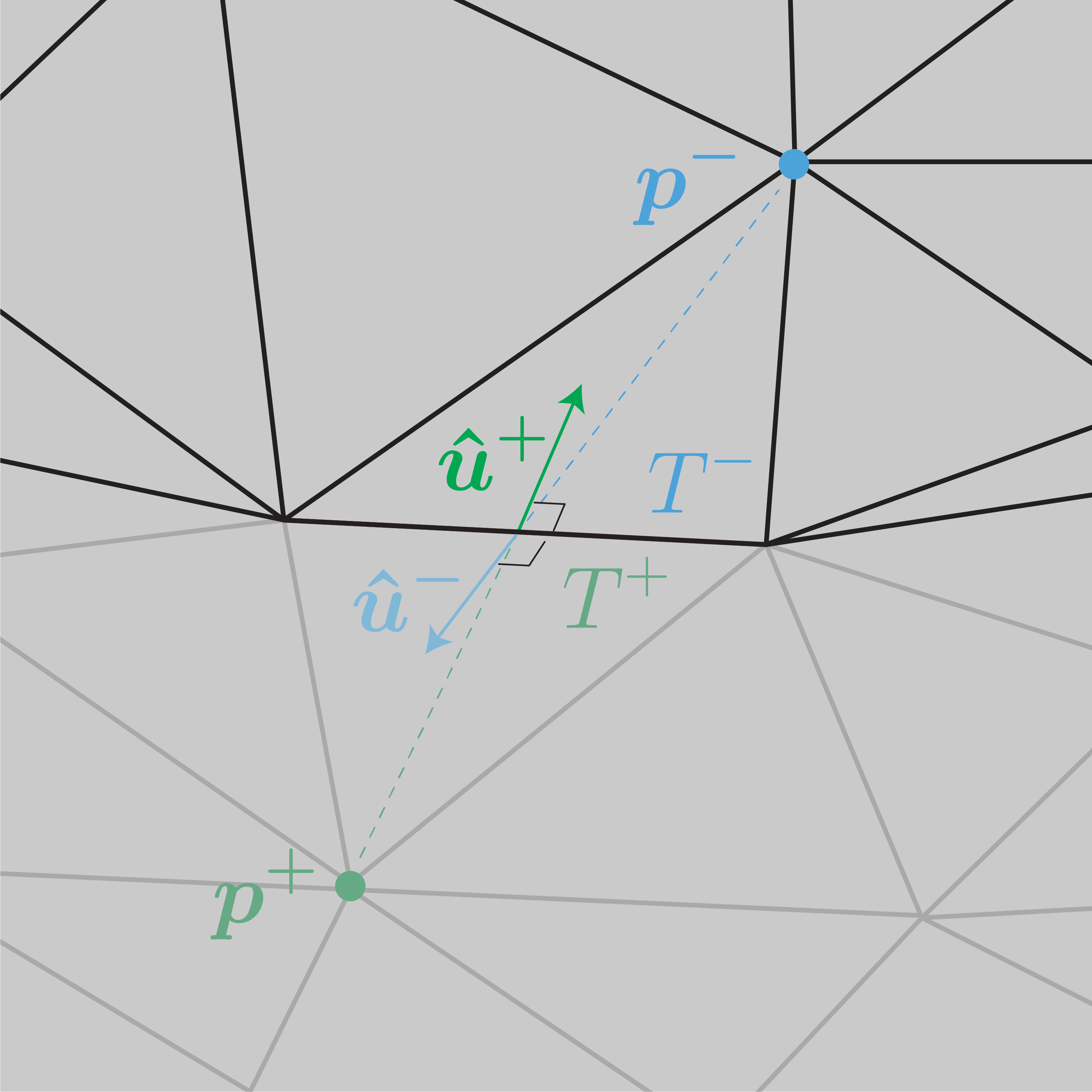}
\caption{Close-up view of a geometric configuration relevant to the line-integral terms. The mesh of a scatterer goes through an interface between two layers with properties ($\varepsilon_\ell, \mu_\ell$) and ($\varepsilon_{\ell + 1}, \mu_{\ell + 1}$). All triangle pairs that are modeling this feature have their common edge exactly on the interface.}
\label{fig:line_integrals}
\end{figure}

During the matrix-filling process, if the surface of the scattering body passes through one or more interfaces, as in the example of Fig.~\ref{fig:line_integrals}, then the evaluation of Eq.~\eqref{eq:Kmn_sec} requires the addition of testing ($\ell_t$) and basis ($\ell_b$) line integrals
\begin{align}
    \ell_t &= \varepsilon_m \varepsilon_n^{-1} \int_{\partial T_{\xi_1}} \mathrm{~d} \ell \, \mathbf{f}_{\xi_1,B}(\mathbf{r}) \cdot \hat{\mathbf{u}}_{\xi_1}^\pm \int_{T_{\xi_2}^\pm} \mathrm{~d} S^{\prime}\, \hat{\mathbf{z}} \cdot\left[\mathbf{f}_{\xi_2,B}\left(\mathbf{r}^{\prime}\right) \times\left(\mathbf{r}-\mathbf{r}^{\prime}\right)\right] \rho^{-1} \partial_{\rho} \partial_{z} g_B^{\mathrm{TM}}\left(\mathbf{r}, \mathbf{r}^{\prime}\right)\,, \label{eq:testing_line_int} \\
    \ell_b &= -\int_{\partial T_{\xi_2}} \mathrm{~d} \ell^{\prime}\, \mathbf{f}_{\xi_2,B}\left(\mathbf{r}^{\prime}\right) \cdot \hat{\mathbf{u}}_{\xi_2}^\pm \int_{T_{\xi_1}^\pm} \mathrm{~d} S\, \hat{\mathbf{z}} \cdot\left[\mathbf{f}_{\xi_1,B}(\mathbf{r}) \times\left(\mathbf{r}-\mathbf{r}^{\prime}\right)\right] \rho^{-1} \partial_{\rho} \partial_{z^\prime} g_B^{\mathrm{TE}}\left(\mathbf{r}, \mathbf{r}^{\prime}\right)\,.
    \label{eq:basis_line_int}
\end{align}

Within these line integral expressions, the shared edge of the two triangles associated with the RWG test (basis) function $\mathbf{f}_{\xi_1,B}$ ($\mathbf{f}_{\xi_2,B}$) is represented by $\partial T_{\xi_1}$ ($\partial T_{\xi_2}$). The vector $\hat{\mathbf{u}}_{\xi_1}^\pm$ ($\hat{\mathbf{u}}_{\xi_2}^\pm$) defines the outward pointing unit normal to this edge, where the $\pm$ index is determined by the specific triangle under evaluation. Furthermore, the nested surface integral is evaluated over $T_{\xi_2}^\pm$ ($T_{\xi_1}^\pm$), which corresponds to an individual triangle belonging to the basis (test) function $\mathbf{f}_{\xi_2,B}$ ($\mathbf{f}_{\xi_1,B}$). This approach is highly advantageous for numerical implementation, as it allows matrix elements to be computed using half-RWG contributions. The inclusion of the testing line integral is strictly required only when the testing RWG function spans across a layer interface -- with its central shared edge aligning perfectly with the interface -- and the associated basis function (whether full or half-RWG) is located within those same two bounding layers~\cite{Chen2012}. The condition for adding the basis line integral follows an identical logic. Lastly, by applying the duality principle~\cite{Chew_1995}, the equivalent magnetic type quantities $\mathbf{D}_{H,B}^{\mathrm{sec}}$ and $\mathbf{K}_{H,B}^{\mathrm{sec}}$ can be derived. This is achieved by systematically swapping $(\dots)_E \leftrightarrow {(\dots)_H}$, $\varepsilon \leftrightarrow \mu$ and $(\dots)^{\mathrm{TE}} \leftrightarrow (\dots)^{\mathrm{TM}}$.

\section{Numerical Implementation} \label{sec:num_imp}

\subsection{Singularity Subtraction for Scalar Green's Function} \label{subsec:sing_sub}

As mentioned in the previous section, the integrand in Eq.~\eqref{eq:scalar_g_TE_TM} has a singular behavior as $k_\rho \rightarrow 0$. Although these integrals (we consider both $\nu = \mathrm{TE}$ and $\nu = \mathrm{TM}$) exhibit pole singularities at the origin, they mathematically cancel out once inserted into the expression for the dyadic Green’s tensor. Thus, they have no impact on the final evaluation of the tensor, and they can be safely isolated and extracted as follows~\cite{Chew_2008}
\begin{align}
    I\left(\mathbf{r}, \mathbf{r}^{\prime}\right)= & \int_0^{\infty} \frac{dk_\rho}{k_\rho}\left[\frac{1}{k_{mz}}J_0\left(k_\rho \rho\right)F_B^{\nu}\left(k_\rho, z, z^{\prime}\right)-\frac{1}{k_{m}}F_B^{\nu}\left(0, z, z^{\prime}\right) \frac{\zeta^2}{k_\rho^2+\zeta^2}\right] \nonumber \\
    & +\frac{1}{k_{m}}F_B^{\nu}\left(0, z, z^{\prime}\right) \zeta^2 \int_0^{\infty} \frac{d k_\rho}{k_\rho\left(k_\rho^2+\zeta^2\right)} = I_R\left(\mathbf{r}, \mathbf{r}^{\prime}\right) + I_S\left(\mathbf{r}, \mathbf{r}^{\prime}\right) \,,
\end{align}
where $I_R\left(\mathbf{r}, \mathbf{r}^{\prime}\right)$ is now well-behaved, while $I_S\left(\mathbf{r}, \mathbf{r}^{\prime}\right)$ can be integrated in closed form
\begin{align}
    I_S\left(\mathbf{r}, \mathbf{r}^{\prime}\right) & =\lim_{\Lambda \rightarrow 0} \frac{1}{k_{m}} F_B^{\nu}\left(0, z, z^{\prime}\right) \int_\Lambda^{\infty} d k_\rho\left[\frac{1}{k_\rho}-\frac{k_\rho}{k_\rho^2+\zeta^2}\right] \nonumber \\
    & =\frac{1}{k_{m}}F_B^{\nu}\left(0, z, z^{\prime}\right) \lim _{\Lambda \rightarrow 0}\left[\ln k_\rho-\frac{1}{2} \ln \left(k_\rho^2+\zeta^2\right)\right]_\Lambda^{\infty} \nonumber \\
    & =\frac{1}{k_{m}}F_B^{\nu}\left(0, z, z^{\prime}\right) \lim _{\Lambda \rightarrow 0}\left[-\ln \Lambda+\frac{1}{2} \ln \left(\Lambda^2+\zeta^2\right)\right] \nonumber \\
    & =-\frac{1}{k_{m}}F_B^{\nu}\left(0, z, z^{\prime}\right) \lim _{\Lambda \rightarrow 0} \ln \Lambda+\frac{1}{k_{m}}F_B^{\nu}\left(0, z, z^{\prime}\right) \ln \zeta \,.
\end{align}
As a result, the first singular term will be canceled in the dyadic Green’s functions or will contribute to a nonphysical field; hence, it can be ignored, which leads to
\begin{equation}
    I_S\left(\mathbf{r}, \mathbf{r}^{\prime}\right) = \frac{1}{k_{m}}F_B^{\nu}\left(0, z, z^{\prime}\right) \ln \zeta \,,
\end{equation}
where the selection of the parameter $\zeta$ does not affect the singularity subtraction technique.

\subsection{Evaluation of Sommerfeld Integrals} \label{subsec:sommerfeld}

\begin{figure}[htbp]
    \centering
    \includegraphics[width=0.5\columnwidth]{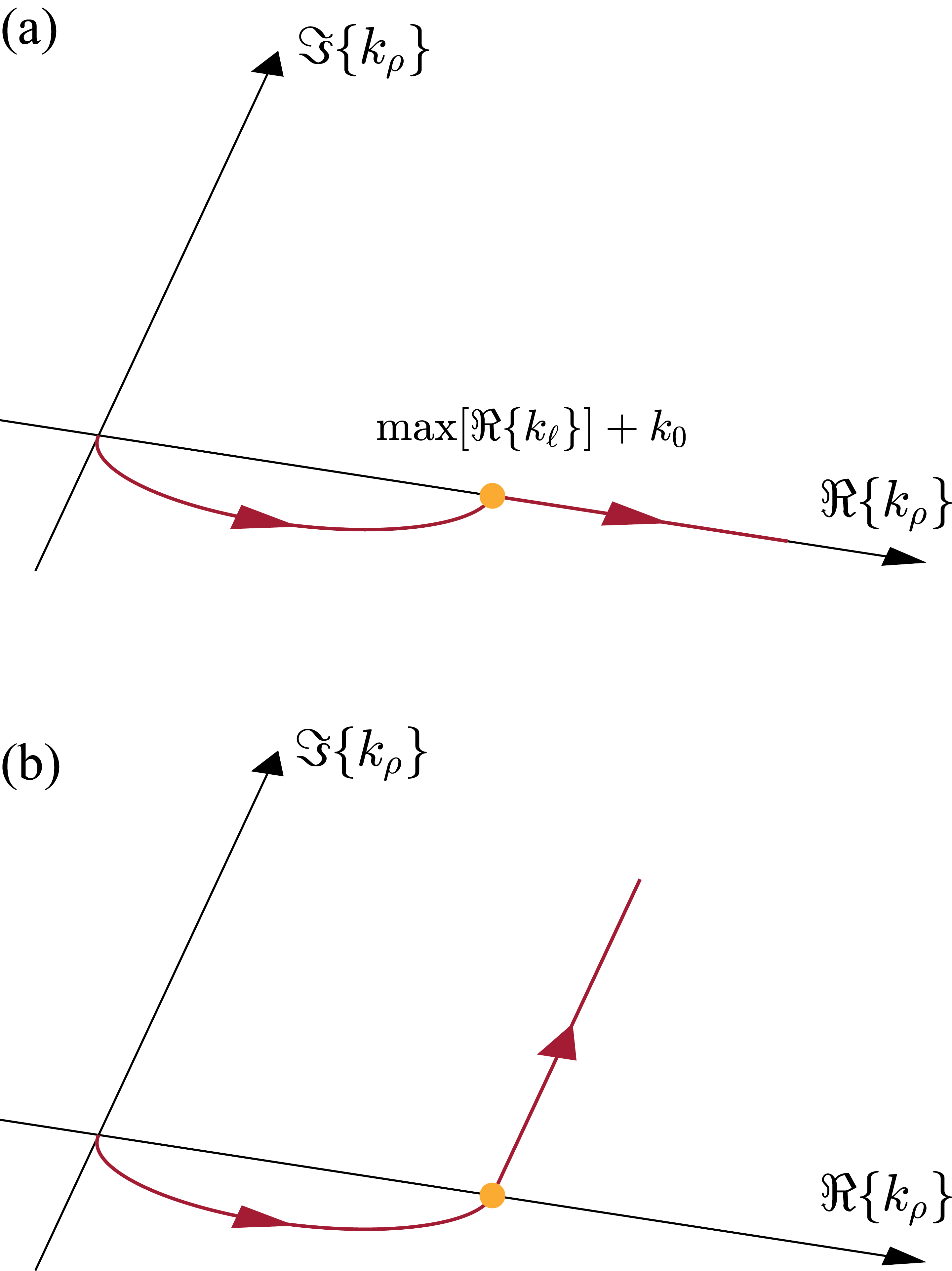}
    \caption{Integration contours in the complex transverse wavenumber $k_\rho$-plane for the evaluation of Sommerfeld integrals. The path adapts dynamically, based on the vertical distance $\left| z - z^{\prime} \right|$, by following the (a) real or (b) imaginary axis after the semi-ellipse. The latter starts from the origin and ends at $\max \left[ \Re \left\{ k_{\ell} \right\} \right] + k_0$, where $\max \left[ \Re \left\{ k_{\ell} \right\} \right]$ is the maximum real part of all the wavenumbers in the layers ($\ell = 1,...,L$) and $k_0$ is the free space wavenumber, which is added as a safety margin.}
    \label{fig:integration_paths}
\end{figure}

Computing the layered medium Green's function hinges on the accurate numerical evaluation of Sommerfeld integrals, as the one defined in Eq.~\eqref{eq:scalar_g_TE_TM}. This task presents a significant computational hurdle due to the mathematical singularities and highly oscillatory nature of the corresponding integrands. Hence, the integration trajectory must be carefully designed. To achieve fast and stable numerical convergence, our implementation dynamically tailors the integration contour based on the absolute vertical separation $\left| z - z^{\prime} \right|$ between the source and observation coordinates \cite{Paulus2000, Mavrikakis2026}. Thus, when this vertical distance is sufficiently large, the exponential decay inherent to the propagation factor dominates the integrand's behavior. Under these conditions, the integration path initially traces a semi-elliptical detour starting from the origin to safely navigate around singularities. It then merges back onto the real axis, specifically beyond the highest wavenumber present in the stratified system, and continues toward infinity, as illustrated in Fig.~\ref{fig:integration_paths}(a).

In contrast, when the vertical distance $\left|z - z^{\prime} \right|$ is small, the integrand's decay along the real axis becomes impractically slow. To preserve computational efficiency in this case, the integration trajectory is modified. After completing the initial semi-elliptical segment, the path is redirected to follow a trajectory parallel to the imaginary axis, as depicted in Fig.~\ref{fig:integration_paths}(b). In this case, the Hankel function $H_n^{(1)}(k_\rho \rho)$ for large imaginary values leads to a fast integrand decay. By actively selecting the optimal contour based on the problem geometry, this approach guarantees accelerated convergence and robust quadrature for the required Sommerfeld integrals. Notably, the integrands contain Bessel or Hankel functions for integration along the real or parallel to the imaginary axis, respectively.

As mentioned, computing the layered medium Green's function and its associated derivatives in Eqs.~\eqref{eq:Dmn_sec} and~\eqref{eq:Kmn_sec} presents a major numerical hurdle due to the nature of the Sommerfeld integrands. In layered media structures, the main contribution to these integrals comes from large transverse wavenumbers $k_\rho$, i.e.~the quasi-static limit. Because the integrand varies sharply and irregularly with respect to the radial distance $\rho$ and the vertical positions $z$ and $z^\prime$, standard numerical integration and interpolation techniques become highly inefficient. To resolve this, we adopt the methodology from~\cite{Atkins2010, Atkins2014_thesis, Pratama2015, Hohenester2024} and partition the scalar Green's function into a well-behaved smooth component, $g_B^{\nu,R}\left(\mathbf{r}, \mathbf{r}^{\prime}\right)$, and a quasi-static component, $g_B^{\nu,Q}\left(\mathbf{r}, \mathbf{r}^{\prime}\right)$. Hence, the smooth term can be integrated directly with high accuracy, while the analytically calculated quasi-static terms are added back to reconstruct the complete Green's function. Notably, any short distance singularities -- which are now confined entirely within the quasi-static expressions -- are rigorously resolved using singularity cancellation methods~\cite{Taylor2003, DEla2011, Sarraf2013}.

\subsubsection{Intra-Layer Integrands for Half-Spaces} \label{ssubsec:intra_tb}

The secondary wave interactions between the source layer $m$ and observation layer $n$ can be encapsulated in the $2 \times 2$ complex transfer matrix $\mathbf{M}_{n,m}^{\nu}(k_\rho)$, where $\nu \in \{\text{TE}, \text{TM}\}$ denotes the wave polarization. This matrix maps the up-going and down-going wave amplitudes ($A^+$ and $A^-$) from the source layer to the observation layer as follows
\begin{equation}
    \begin{bmatrix} 
        A_{n}^+ \\ 
        A_{n}^- 
    \end{bmatrix} 
    = \mathbf{M}_{n,m}^{\nu}(k_\rho) 
    \begin{bmatrix} 
        A_{m}^+ \\ 
        A_{m}^- 
    \end{bmatrix} \,.
    \label{eq:wave_coefficients}
\end{equation}
The elements $\left[\mathbf{M}_{n,m}^{\nu}(k_\rho) \right]_{(i,j)}$ dictate the field propagation; they are derived from the boundary conditions of the layered media and represent ratios of the generalized transmission and reflection coefficients.

Let us define the following function
\begin{equation}
    I_i(k_\rho, \mathbf{r}, \mathbf{r}^{\prime}) = \frac{j e^{j k_{mz} Z(z, z^\prime)}}{4\pi k_{mz}} \Lambda_i (k_\rho \rho)\,,
\end{equation}
where $Z(z, z^\prime) = \left| z + z^\prime - 2 z_{t} \right|$, $z_t$ is the $z$-coordinate of the uppermost ($t = L-1$) or lowest interface ($t = 1$), $\Lambda_i(x) = J_i(x)$ for integration along the semi-ellipse and the real axis, $\Lambda_i(x) = H_i^{(1)}(x)$ for integration along the imaginary axis, and $i=0,1$. For the quasi-static contribution, we have the corresponding functions
\begin{align}
    I_0^{q}(k_\rho, \mathbf{r}, \mathbf{r}^{\prime}) &= \frac{j e^{j q Z^q(z, z^\prime)}}{4\pi} \Lambda_0(k_\rho \rho)\,, \\
    I_1^{q}(k_\rho, \mathbf{r}, \mathbf{r}^{\prime}) &= \mathrm{sign} \left[ \Re(k_\rho) \right] \frac{j e^{j q Z^q(z, z^\prime)}}{4\pi} \Lambda_1(k_\rho \rho)\,,
\end{align}
where $Z^q(z, z^\prime) = Z(z, z^\prime)$ and $q = (-k_\rho^2)^{1/2}$ with $\Im(q) \ge 0$. Hence, the scalar Green's function and its derivatives can be written as
\begin{align}
    g_B^{\nu}\left(\mathbf{r}, \mathbf{r}^{\prime}\right) &= \int_0^{+\infty}\frac{dk_\rho}{k_\rho}\tilde{R}_B^{\nu}(k_\rho) I_0(k_\rho, \mathbf{r}, \mathbf{r}^{\prime}) \,, \\
    \partial_Z g_B^{\nu}\left(\mathbf{r}, \mathbf{r}^{\prime}\right) &= s_z \int_0^{+\infty} \frac{dk_\rho}{k_\rho} \left[ j k_{mz} \tilde{R}_B^{\nu}(k_\rho) I_0(k_\rho, \mathbf{r}, \mathbf{r}^{\prime}) - j \tilde{R}_B^{q,\nu} I_0^q(k_\rho, \mathbf{r}, \mathbf{r}^{\prime}) \right] \,, \\
    \partial^2_{Z} g_B^{\nu}\left(\mathbf{r}, \mathbf{r}^{\prime}\right) &= \int_0^{+\infty} \frac{dk_\rho}{k_\rho} \left[ -k_{mz}^2 \tilde{R}_B^{\nu}(k_\rho) I_0(k_\rho, \mathbf{r}, \mathbf{r}^{\prime}) + q \tilde{R}_B^{q,\nu} I_0^q(k_\rho, \mathbf{r}, \mathbf{r}^{\prime}) \right] \,, \\
    g_{B,s}^{\nu}\left(\mathbf{r}, \mathbf{r}^{\prime}\right) &= \int_0^{+\infty} \frac{dk_\rho}{k_\rho} \left[ k_\rho^2 \tilde{R}_B^{\nu}(k_\rho) I_0(k_\rho, \mathbf{r}, \mathbf{r}^{\prime}) + q \tilde{R}_B^{q,\nu} I_0^q(k_\rho, \mathbf{r}, \mathbf{r}^{\prime}) \right] \,, \\
    \partial_\rho g_B^{\nu}\left(\mathbf{r}, \mathbf{r}^{\prime}\right) &= \int_0^{+\infty} \frac{dk_\rho}{k_\rho} \left[ -k_\rho \tilde{R}_B^{\nu}(k_\rho) I_1(k_\rho, \mathbf{r}, \mathbf{r}^{\prime}) - j \tilde{R}_B^{q,\nu} I_1^q(k_\rho, \mathbf{r}, \mathbf{r}^{\prime}) \right] \,, \\
    \partial_{\rho Z} g_B^{\nu}\left(\mathbf{r}, \mathbf{r}^{\prime}\right) &= s_z \int_0^{+\infty} \frac{dk_\rho}{k_\rho} \left[ -j k_{mz} k_\rho \tilde{R}_B^{\nu}(k_\rho) I_1(k_\rho, \mathbf{r}, \mathbf{r}^{\prime}) + q \tilde{R}_B^{q,\nu} I_1^q(k_\rho, \mathbf{r}, \mathbf{r}^{\prime}) \right] \,,
\end{align}
where $s_z = 1$ for the top layer, $s_z = -1$ for the bottom layer, and $\tilde{R}_B^{\nu}(k_\rho)$ is the total reflection coefficient for the entire layered structure
\begin{align}
    \tilde{R}_B^{\nu}(k_\rho)=\left\{\begin{array}{lll}
    +\cfrac{\left[\mathbf{M}_{n,m}^{\nu}(k_\rho) \right]_{(1,0)}}{\left[\mathbf{M}_{n,m}^{\nu}(k_\rho) \right]_{(0,0)}}\,, & \, \ell = 1 \\
    -\cfrac{\left[\mathbf{M}_{n,m}^{\nu}(k_\rho) \right]_{(0,1)}}{\left[\mathbf{M}_{n,m}^{\nu}(k_\rho) \right]_{(0,0)}}\,, & \, \ell = L \end{array} \right. \,,
\end{align}
when either the bottom or top layers are considered. Accordingly, in the quasi-static limit we have $\tilde{R}_B^{q,\nu}$ which is just the reflection coefficient of the lowest or uppermost interface.

For the unbounded top or bottom layers, the fields interact with a single interface. Let $Z^q(z, z^\prime) = \left| z + z^\prime - 2z_t \right|$ denote the vertical distance to the image source~\cite{Knoll2000}. The vertical propagation direction relative to the interface is defined as $s_z = 1$ for the top layer and $s_z = -1$ for the bottom layer. The analytical spatial forms for the quasi-static derivatives are
\begin{align}
    \partial_Z g_B^{q,\nu}(\mathbf{r}, \mathbf{r}^{\prime}) &= s_z \tilde{R}_B^{q,\nu} \frac{\ln(Z^q(z, z^\prime) + R)}{4\pi} \,, \\
    \partial^2_{Z} g_B^{q,\nu}(\mathbf{r}, \mathbf{r}^{\prime}) &= \tilde{R}_B^{q,\nu} \frac{1}{4\pi R} \,, \\
    g_{B,s}^{q,\nu}(\mathbf{r}, \mathbf{r}^{\prime}) &= \tilde{R}_B^{q,\nu} \frac{1}{4\pi R} \,, \\
    \partial_\rho g_B^{q,\nu}(\mathbf{r}, \mathbf{r}^{\prime}) &= -\tilde{R}_B^{q,\nu} \frac{R - Z^q(z, z^\prime)}{4\pi \rho} \,, \\
    \partial_{\rho Z} g_B^{q,\nu}(\mathbf{r}, \mathbf{r}^{\prime}) &= s_z \tilde{R}_B^{q,\nu} \frac{1 - Z^q(z, z^\prime)/R}{4\pi \rho} \,,
\end{align}
where $R = ( \rho^2 + [Z^q(z, z^\prime)]^2)^{1/2}$.

\subsubsection{Intra-Layer Integrands for Bounded Layers} \label{ssubsec:intra_in}

Let us define the following functions
\begin{align}
    I_{0,\pm}(k_\rho, z, z^\prime) &= \frac{j e^{j k_{mz} Z_{\pm}(z, z^\prime)}}{4\pi k_{mz}}\,, \\
    I_{1,\pm}(k_\rho, z, z^\prime) &= \frac{j e^{j k_{mz} \left[ 2 h_m - Z_{\pm}(z, z^\prime) \right]}}{4\pi k_{mz}}\,,
\end{align}
where $h_m$ is the thickness of layer $m$, $Z_{+}(z, z^\prime) = z + z^\prime - 2 z_{m-1}$ is the combined elevation above the bottom interface of layer $m$, and $Z_{-}(z, z^\prime) = z - z^\prime + h_m$ is the shifted relative vertical separation. For the quasi-static contribution, we have the corresponding functions
\begin{align}
    I_{0,\pm}^{q}(k_\rho, \mathbf{r}, \mathbf{r}^{\prime}) &= \frac{j e^{j q Z^q_{\pm}(z, z^\prime)}}{4\pi}\,, \\
    I_{1,\pm}^{q}(k_\rho, \mathbf{r}, \mathbf{r}^{\prime}) &= \frac{j e^{j q \left[ 2 h_m - Z^q_{\pm}(z, z^\prime) \right]}}{4\pi}\,,
\end{align}
where $Z^{q}_{+}(z, z^\prime) = \left| z + z^\prime - 2 z_{m} \right|$ is the vertical distance to the image source reflected across the upper interface and $Z^{q}_{-}(z, z^\prime) = \left| z + z^\prime - 2 z_{m-1} \right|$ is the vertical distance to the image source reflected across the lower interface.

For the scalar Green's function and its derivatives we have
\begin{align}
    g_{B,-}^{\nu}\left(\mathbf{r}, \mathbf{r}^{\prime}\right) &= \int_0^{+\infty}\frac{dk_\rho}{k_\rho} \Lambda_0(k_\rho \rho) \left\{ \sum_{\kappa=0}^1\left[\mathbf{M}_{n,m}^{\nu}(k_\rho) \right]_{(\kappa,\kappa)} I_{\kappa,-}(k_\rho, z, z^\prime) \right\} \,, \\
    \partial_{Z} g_{B,-}^{\nu}\left(\mathbf{r}, \mathbf{r}^{\prime}\right) &=j \int_0^{+\infty} \frac{dk_\rho}{k_\rho} k_{mz} \Lambda_0(k_\rho \rho) \left\{ \sum_{\kappa=0}^1 (-1)^{\kappa}\left[\mathbf{M}_{n,m}^{\nu}(k_\rho) \right]_{(\kappa,\kappa)} I_{\kappa,-}(k_\rho, z, z^\prime) \right\} \,, \\
    \partial^2_{Z} g_{B,-}^{\nu}\left(\mathbf{r}, \mathbf{r}^{\prime}\right) &= -\int_0^{+\infty} \frac{dk_\rho}{k_\rho} k_{mz}^2 \Lambda_0(k_\rho \rho) \left\{ \sum_{\kappa=0}^1\left[\mathbf{M}_{n,m}^{\nu}(k_\rho) \right]_{(\kappa,\kappa)} I_{\kappa,-}(k_\rho, z, z^\prime) \right\} \,, \\
    g_{B,s,-}^{\nu}\left(\mathbf{r}, \mathbf{r}^{\prime}\right) &= \int_0^{+\infty} dk_\rho k_\rho \Lambda_0(k_\rho \rho) \left\{ \sum_{\kappa=0}^1\left[\mathbf{M}_{n,m}^{\nu}(k_\rho) \right]_{(\kappa,\kappa)} I_{\kappa,-}(k_\rho, z, z^\prime) \right\} \,, \\
    \partial_\rho g_{B,-}^{\nu}\left(\mathbf{r}, \mathbf{r}^{\prime}\right) &= -\int_0^{+\infty} dk_\rho \Lambda_1(k_\rho \rho) \left\{ \sum_{\kappa=0}^1\left[\mathbf{M}_{n,m}^{\nu}(k_\rho) \right]_{(\kappa,\kappa)} I_{\kappa,-}(k_\rho, z, z^\prime) \right\} \,, \\
    \partial_{\rho Z} g_{B,-}^{\nu}\left(\mathbf{r}, \mathbf{r}^{\prime}\right) &= -j \int_0^{+\infty} dk_\rho k_{mz} \Lambda_1(k_\rho \rho) \left\{ \sum_{\kappa=0}^1 (-1)^{\kappa}\left[\mathbf{M}_{n,m}^{\nu}(k_\rho) \right]_{(\kappa,\kappa)} I_{\kappa,-}(k_\rho, z, z^\prime) \right\} \,,
\end{align}
where no quasi-static asymptote has been subtracted, since this part accounts for the second order reflections that occur in cases where the quasi-static image is always displaced away from the source and observation points~\cite{Atkins2014_thesis}. Additionally, we have
\begin{align}
    g_{B,+}^{\nu}\left(\mathbf{r}, \mathbf{r}^{\prime}\right) &= \int_0^{+\infty}\frac{dk_\rho}{k_\rho} \Lambda_0(k_\rho \rho) \left\{ \sum_{\kappa=0}^1\left[\mathbf{M}_{n,m}^{\nu}(k_\rho) \right]_{(\kappa,1-\kappa)} I_{\kappa,+}(k_\rho, z, z^\prime) \right\} \,, \\
    \partial_Z g_{B,+}^{\nu}\left(\mathbf{r}, \mathbf{r}^{\prime}\right) &=j \int_0^{+\infty} \frac{dk_\rho}{k_\rho} \Lambda_0(k_\rho \rho) \left\{ k_{mz} \left[ \sum_{\kappa=0}^1 (-1)^{\kappa} \left[\mathbf{M}_{n,m}^{\nu}(k_\rho) \right]_{(\kappa,1-\kappa)} I_{\kappa,+}(k_\rho, z, z^\prime) \right] \right. \nonumber \\
    &\left.\phantom{=j \int_0^{+\infty} \frac{dk_\rho}{k_\rho} \Lambda_0(k_\rho \rho) k_{mz}} - \left[ \tilde{R}_{B,\downarrow}^{q,\nu} I_{0,+}^q(k_\rho, z, z^\prime) - \tilde{R}_{B,\uparrow}^{q,\nu} I_{1,+}^q(k_\rho, z, z^\prime) \right] \right\} \,, \\
    \partial^2_{Z} g_{B,+}^{\nu}\left(\mathbf{r}, \mathbf{r}^{\prime}\right) &= -\int_0^{+\infty} \frac{dk_\rho}{k_\rho} \Lambda_0(k_\rho \rho) \left\{ k_{mz}^2 \left[ \sum_{\kappa=0}^1 \left[\mathbf{M}_{n,m}^{\nu}(k_\rho) \right]_{(\kappa,1-\kappa)} I_{\kappa,+}(k_\rho, z, z^\prime) \right] \right. \nonumber \\
    &\left.\phantom{= -\int_0^{+\infty} \frac{dk_\rho}{k_\rho} \Lambda_0(k_\rho \rho)}\,\,\,\,\,\, - q \left[ \tilde{R}_{B,\downarrow}^{q,\nu} I_{0,+}^q(k_\rho, z, z^\prime) + \tilde{R}_{B,\uparrow}^{q,\nu} I_{1,+}^q(k_\rho, z, z^\prime) \right] \right\} \,, \\
    g_{B,s,+}^{\nu}\left(\mathbf{r}, \mathbf{r}^{\prime}\right) &= \int_0^{+\infty} \frac{dk_\rho}{k_\rho} \Lambda_0(k_\rho \rho) \left\{ k_\rho^2 \left[ \sum_{\kappa=0}^1 \left[\mathbf{M}_{n,m}^{\nu}(k_\rho) \right]_{(\kappa,1-\kappa)} I_{\kappa,+}(k_\rho, z, z^\prime) \right] \right. \nonumber \\
    &\left.\phantom{= \int_0^{+\infty} \frac{dk_\rho}{k_\rho} \Lambda_0(k_\rho \rho)}\,\, + q \left[ \tilde{R}_{B,\downarrow}^{q,\nu} I_{0,+}^q(k_\rho, z, z^\prime) + \tilde{R}_{B,\uparrow}^{q,\nu} I_{1,+}^q(k_\rho, z, z^\prime) \right] \right\} \,, \\
    \partial_\rho g_{B,+}^{\nu}\left(\mathbf{r}, \mathbf{r}^{\prime}\right) &= -\int_0^{+\infty} \frac{dk_\rho}{k_\rho} \Lambda_1(k_\rho \rho) \left\{ k_\rho \left[ \sum_{\kappa=0}^1 \left[\mathbf{M}_{n,m}^{\nu}(k_\rho) \right]_{(\kappa,1-\kappa)} I_{\kappa,+}(k_\rho, z, z^\prime) \right] \right. \nonumber \\
    &\left.\phantom{= -\int_0^{+\infty} \frac{dk_\rho}{k_\rho} \Lambda_1(k_\rho \rho) k_\rho} + j \mathrm{sign} \left[ \Re(k_\rho) \right] \left[ \tilde{R}_{B,\downarrow}^{q,\nu} I_{0,+}^q(k_\rho, z, z^\prime) + \tilde{R}_{B,\uparrow}^{q,\nu} I_{1,+}^q(k_\rho, z, z^\prime) \right] \right\} \,, \\
    \partial_{\rho Z} g_{B,+}^{\nu}\left(\mathbf{r}, \mathbf{r}^{\prime}\right) &= -j \int_0^{+\infty} \frac{dk_\rho}{k_\rho} \Lambda_1(k_\rho \rho) \left\{ k_\rho k_{mz} \left[ \sum_{\kappa=0}^1 (-1)^{\kappa} \left[\mathbf{M}_{n,m}^{\nu}(k_\rho) \right]_{(\kappa,1-\kappa)} I_{\kappa,+}(k_\rho, z, z^\prime) \right] \right. \nonumber \\
    &\left.\phantom{= -j \int_0^{+\infty} \frac{dk_\rho}{k_\rho} \Lambda_1(k_\rho \rho) k_\rho} + j q \mathrm{sign} \left[ \Re(k_\rho) \right] \left[ \tilde{R}_{B,\downarrow}^{q,\nu} I_{0,+}^q(k_\rho, z, z^\prime) - \tilde{R}_{B,\uparrow}^{q,\nu} I_{1,+}^q(k_\rho, z, z^\prime) \right] \right\} \,,
\end{align}
where $\tilde{R}_{B,\downarrow}^{q,\nu}$ and $\tilde{R}_{B,\uparrow}^{q,\nu}$ are the reflection coefficients of the interfaces below and above layer $m$, respectively.

The computational evaluation of the generalized transfer matrix $\mathbf{M}_{n,m}^{\nu}(k_\rho)$ defined in Eq.~\eqref{eq:wave_coefficients} is performed using a global matrix assembly method. This approach circumvents the numerical instabilities, such as exponential overflow, typically associated with the direct sequential cascading of layer transfer matrices, particularly when evanescent waves are present ($k_\rho > k_m$)~\cite{Prezlvarez2015}.

For a given $k_\rho$ and wave polarization $\nu$, the wavenumber $z$-component in each layer $\ell$ is computed as $k_{\ell z} = (k_\ell^2 - k_\rho^2)^{1/2}$. At each interface, the continuity of the tangential electric and magnetic fields establishes a local $2 \times 2$ interface transfer matrix that relates the wave amplitudes in adjacent layers. The propagation of these waves across the finite thickness $h_\ell$ of each bounded layer is modeled by the phase factor $e^{j k_{\ell z} h_\ell}$.

Rather than cascading these matrices sequentially, the boundary conditions across all interfaces are aggregated into a single, comprehensive linear system $\mathbf{A} \mathbf{x} = \mathbf{B}$, where $\mathbf{x}$ is a column vector containing the up-going and down-going wave amplitudes, $A_\ell^+$ and $A_\ell^-$, for all layers $\ell \in \{1, \dots, L\}$. The matrices $\mathbf{A}$ and $\mathbf{B}$ are structurally sparse and encode the interface transfer coefficients along with the intra-layer phase delays. To properly model the radiation of secondary fields, Sommerfeld radiation boundary conditions must be enforced at the vertical extremities of the problem's domain. Consequently, the incoming wave amplitudes in the terminal layers are mathematically eliminated, i.e.~$A_1^+ = 0$ and $A_L^- = 0$.

The global linear system is solved numerically via LU factorization. By structuring the right-hand side $\mathbf{B}$ to represent the wave excitation in the source layer $m$, the solution of the system yields the corresponding secondary field amplitudes in all layers. The algorithm systematically extracts the specific $2 \times 2$ block of the global inverse that maps the source wave amplitudes $[A_m^+ \,\,\, A_m^-]^T$ directly to the observation layer wave amplitudes $[A_n^+ \,\,\, A_n^-]^T$. This extracted submatrix is precisely the generalized mapping matrix $\mathbf{M}_{n,m}^{\nu}(k_\rho)$. The elements of this matrix, $\left[\mathbf{M}_{n,m}^{\nu}(k_\rho) \right]_{(i,j)}$, are subsequently utilized to compute the generalized Fresnel coefficients required for the spectral Green's function integrals.

Inside a bounded layer of finite thickness, the source creates primary quasi-static image reflections across both the lower boundary (associated with $\tilde{R}_{B,\downarrow}^{q,\nu}$) and the upper boundary ($\tilde{R}_{B,\uparrow}^{q,\nu}$). As shown before, $Z_-^q(z, z^\prime)$ and $Z_+^q(z, z^\prime)$ are the vertical distances to the lower and upper image sources, respectively, with their corresponding total distances being $R_- = (\rho^2 + [Z_-^q(z, z^\prime)]^2)^{1/2}$ and $R_+ = (\rho^2 + [Z_+^q(z, z^\prime)]^2)^{1/2}$. The quasi-static terms are the superposition of these two boundary interactions
\begin{align}
    \partial_Z g_{B,+}^{q,\nu}(\mathbf{r}, \mathbf{r}^{\prime}) &= \tilde{R}_{B,\downarrow}^{q,\nu} \frac{\ln(Z_-^q(z, z^\prime) + R_-)}{4\pi} - \tilde{R}_{B,\uparrow}^{q,\nu} \frac{\ln(Z_+^q(z, z^\prime) + R_+)}{4\pi} \,, \\
    \partial^2_{Z} g_{B,+}^{q,\nu}(\mathbf{r}, \mathbf{r}^{\prime}) &= \tilde{R}_{B,\downarrow}^{q,\nu} \frac{1}{4\pi R_-} + \tilde{R}_{B,\uparrow}^{q,\nu} \frac{1}{4\pi R_+} \,, \\
    g_{B,s,+}^{q,\nu}(\mathbf{r}, \mathbf{r}^{\prime}) &= \tilde{R}_{B,\downarrow}^{q,\nu} \frac{1}{4\pi R_-} + \tilde{R}_{B,\uparrow}^{q,\nu} \frac{1}{4\pi R_+} \,, \\
    \partial_\rho g_{B,+}^{q,\nu}(\mathbf{r}, \mathbf{r}^{\prime}) &= -\tilde{R}_{B,\downarrow}^{q,\nu} \frac{R_- - Z_-^q(z, z^\prime)}{4\pi \rho} - \tilde{R}_{B,\uparrow}^{q,\nu} \frac{R_+ - Z_+^q(z, z^\prime)}{4\pi \rho} \,, \\
    \partial_{\rho Z} g_{B,+}^{q,\nu}(\mathbf{r}, \mathbf{r}^{\prime}) &= \tilde{R}_{B,\downarrow}^{q,\nu} \frac{1 - Z_-^q(z, z^\prime)/R_-}{4\pi \rho} - \tilde{R}_{B,\uparrow}^{q,\nu} \frac{1 - Z_+^q(z, z^\prime)/R_+}{4\pi \rho} \,.
\end{align}

\subsubsection{Inter-Layer Integrands} \label{ssubsec:inter}

Let us define the inter-layer absolute vertical separation as $Z(z, z^\prime) = \left| z - z^\prime \right|$ and the following functions
\begin{align}
    I_0^{q}(k_\rho, \mathbf{r}, \mathbf{r}^{\prime}) &= \frac{j e^{j q Z(z, z^\prime)}}{4\pi} \Lambda_0(k_\rho \rho)\,, \\
    I_1^{q}(k_\rho, \mathbf{r}, \mathbf{r}^{\prime}) &= \mathrm{sign} \left[ \Re(k_\rho) \right] \frac{j e^{j q Z(z, z^\prime)}}{4\pi} \Lambda_1(k_\rho \rho)\,.
\end{align}

Let $F_{B,nm}^{\nu}(k_\rho, z, z^\prime)$ denote the propagation factor from the source layer $m$ to the observation layer $n$. This quantity incorporates the generalized transfer matrix $\mathbf{M}_{n,m}^{\nu}(k_\rho)$ alongside the inter-layer phase propagation arrays, i.e.~from the source to the interfaces, and the interfaces to the observation point. For the inter-layer scalar Green's function and its full set of spatial derivatives, the following Sommerfeld integrals are evaluated
\begin{align}
    g_B^{\nu}\left(\mathbf{r}, \mathbf{r}^{\prime}\right) &= \int_0^{+\infty} \frac{dk_\rho}{k_\rho} F_{B,nm}^{\nu}(k_\rho, z, z^\prime) \Lambda_0(k_\rho \rho) \,, \\
    \partial_z g_B^{\nu}\left(\mathbf{r}, \mathbf{r}^{\prime}\right) &= \int_0^{+\infty} \frac{dk_\rho}{k_\rho} \left[ \partial_z F_{B,nm}^{\nu}(k_\rho, z, z^\prime) \Lambda_0(k_\rho \rho) - j \, \mathrm{sign}(n-m) \tilde{T}_B^{q,\nu} I_0^q(k_\rho, \mathbf{r}, \mathbf{r}^{\prime}) \right] \,, \\
    \partial_{z^\prime} g_B^{\nu}\left(\mathbf{r}, \mathbf{r}^{\prime}\right) &= \int_0^{+\infty} \frac{dk_\rho}{k_\rho} \left[ \partial_{z^\prime} F_{B,nm}^{\nu}(k_\rho, z, z^\prime) \Lambda_0(k_\rho \rho) + j \, \mathrm{sign}(n-m) \tilde{T}_B^{q,\nu} I_0^q(k_\rho, \mathbf{r}, \mathbf{r}^{\prime}) \right] \,, \\
    \partial_{zz^{\prime}} g_B^{\nu}\left(\mathbf{r}, \mathbf{r}^{\prime}\right) &= \int_0^{+\infty} \frac{dk_\rho}{k_\rho} \left[ \partial_{zz^\prime} F_{B,nm}^{\nu}(k_\rho, z, z^\prime) \Lambda_0(k_\rho \rho) - q \tilde{T}_B^{q,\nu} I_0^q(k_\rho, \mathbf{r}, \mathbf{r}^{\prime}) \right] \,, \\
    g_{B,s}^{\nu}\left(\mathbf{r}, \mathbf{r}^{\prime}\right) &= \int_0^{+\infty} \frac{dk_\rho}{k_\rho} \left[ k_\rho^2 F_{B,nm}^{\nu}(k_\rho, z, z^\prime) \Lambda_0(k_\rho \rho) + q \tilde{T}_B^{q,\nu} I_0^q(k_\rho, \mathbf{r}, \mathbf{r}^{\prime}) \right] \,, \\
    \partial_\rho g_B^{\nu}\left(\mathbf{r}, \mathbf{r}^{\prime}\right) &= \int_0^{+\infty} \frac{dk_\rho}{k_\rho} \left[ -k_\rho F_{B,nm}^{\nu}(k_\rho, z, z^\prime) \Lambda_1(k_\rho \rho) - j \tilde{T}_B^{q,\nu} I_1^q(k_\rho, \mathbf{r}, \mathbf{r}^{\prime}) \right] \,, \\
    \partial_{\rho z} g_B^{\nu}\left(\mathbf{r}, \mathbf{r}^{\prime}\right) &= \int_0^{+\infty} \frac{dk_\rho}{k_\rho} \left[ -k_\rho \partial_z F_{B,nm}^{\nu}(k_\rho, z, z^\prime) \Lambda_1(k_\rho \rho) + \mathrm{sign}(n-m) q \tilde{T}_B^{q,\nu} I_1^q(k_\rho, \mathbf{r}, \mathbf{r}^{\prime}) \right] \,, \\
    \partial_{\rho z^\prime} g_B^{\nu}\left(\mathbf{r}, \mathbf{r}^{\prime}\right) &= \int_0^{+\infty} \frac{dk_\rho}{k_\rho} \left[ -k_\rho \partial_{z^\prime} F_{B,nm}^{\nu}(k_\rho, z, z^\prime) \Lambda_1(k_\rho \rho) - \mathrm{sign}(n-m) q \tilde{T}_B^{q,\nu} I_1^q(k_\rho, \mathbf{r}, \mathbf{r}^{\prime}) \right] \,,
\end{align}
where $\tilde{T}_B^{q,\nu}$ represents the inter-layer quasi-static transmission coefficient mapping the fields from the source layer $m$ directly to the observation layer $n$. Because the quasi-static fields decay exponentially across finite distances, the static singularity only manifests across a single shared boundary. Consequently, if the source and observation points reside in non-adjacent layers ($|n - m| > 1$), the quasi-static transmission coefficient vanishes, i.e.~$\tilde{T}_B^{q,\nu} = 0$.

The propagation factor $F_{B,nm}^{\nu}(k_\rho, z, z^\prime)$ is constructed by superposing the four possible inter-layer wave interactions between the source layer $m$ and the observation layer $n$. To account for the phase accumulated by these waves as they travel to and from the layer interfaces, we define the vertical elevation distances for the observation and source points.

For an observation point $z$ in layer $n$ and a source point $z^\prime$ in layer $m$, the phase propagation distances associated with the up-going ($\kappa=0$) and down-going ($\kappa=1$) observation waves, and the up-going ($\tau=0$) and down-going ($\tau=1$) source excitations are defined as
\begin{align}
    Z_{n}^{(0)}(z) &= z - z_{n-1} \,, & Z_{m}^{(0)}(z^\prime) &= z_m - z^\prime \,, \\
    Z_{n}^{(1)}(z) &= z_n - z \,, & Z_{m}^{(1)}(z^\prime) &= z^\prime - z_{m-1} \,.
\end{align}
Note that for the semi-infinite top and bottom half-spaces, only the outgoing wave direction is physically valid. Using the elements of the generalized inter-layer transfer matrix $\left[\mathbf{M}_{n,m}^{\nu}(k_\rho)\right]_{(\kappa,\tau)}$, the total secondary field propagator is evaluated as
\begin{equation}
    F_{B,nm}^{\nu}(k_\rho, z, z^\prime) = \frac{j}{4\pi k_{mz}} \sum_{\kappa=0}^1 \sum_{\tau=0}^1 \left[\mathbf{M}_{n,m}^{\nu}(k_\rho)\right]_{(\kappa,\tau)} e^{j \left[ k_{nz} Z_{n}^{(\kappa)}(z) + k_{mz} Z_{m}^{(\tau)}(z^\prime) \right]} \,.
    \label{eq:F_secondary}
\end{equation}

Because the secondary fields are formulated as continuous exponential phase functions, their spatial derivatives can be extracted analytically. Applying the chain rule to Eq.~\eqref{eq:F_secondary}, we obtain the corresponding vertical derivatives with respect to the observation height $z$ and source height $z^\prime$ as follows
\begin{align}
    \partial_z F_{B,nm}^{\nu}(k_\rho, z, z^\prime) &= \frac{j}{4\pi k_{mz}} \sum_{\kappa=0}^1 \sum_{\tau=0}^1 j k_{nz} (-1)^\kappa \left[\mathbf{M}_{n,m}^{\nu}(k_\rho)\right]_{(\kappa,\tau)} e^{j \left[ k_{nz} Z_{n}^{(\kappa)}(z) + k_{mz} Z_{m}^{(\tau)}(z^\prime) \right]} \,, \\
    \partial_{z^\prime} F_{B,nm}^{\nu}(k_\rho, z, z^\prime) &= \frac{j}{4\pi k_{mz}} \sum_{\kappa=0}^1 \sum_{\tau=0}^1 -j k_{mz} (-1)^\tau \left[\mathbf{M}_{n,m}^{\nu}(k_\rho)\right]_{(\kappa,\tau)} e^{j \left[ k_{nz} Z_{n}^{(\kappa)}(z) + k_{mz} Z_{m}^{(\tau)}(z^\prime) \right]} \,, \\
    \partial_{zz^\prime} F_{B,nm}^{\nu}(k_\rho, z, z^\prime) &= \frac{j}{4\pi k_{mz}} \sum_{\kappa=0}^1 \sum_{\tau=0}^1 k_{nz} k_{mz} (-1)^{\kappa+\tau} \left[\mathbf{M}_{n,m}^{\nu}(k_\rho)\right]_{(\kappa,\tau)} e^{j \left[ k_{nz} Z_{n}^{(\kappa)}(z) + k_{mz} Z_{m}^{(\tau)}(z^\prime) \right]} \,.
\end{align}
These analytical forms are subsequently combined with the inter-layer quasi-static limits to construct the inter-layer Green's function integrands.

For observation and source points located in different, but strictly adjacent layers, the quasi-static components map the direct transmission through the shared interface. Here, the relevant vertical distance is the direct separation $Z^q(z, z^\prime) = \left| z - z^\prime \right|$. The inter-layer propagation direction is dictated by $s_z = \text{sign}(n - m)$, where $s_z = 1$ for upward propagation and $s_z = -1$ for downward propagation. Note that Green's function derivatives behave differently with respect to the observation and source coordinates due to the directionality of the inter-layer transmission
\begin{align}
    \partial_z g_B^{q,\nu}(\mathbf{r}, \mathbf{r}^{\prime}) &= s_z \tilde{T}_B^{q,\nu} \frac{\ln(Z^q(z, z^\prime) + R)}{4\pi} \,, \\
    \partial_{z^\prime} g_B^{q,\nu}(\mathbf{r}, \mathbf{r}^{\prime}) &= -s_z \tilde{T}_B^{q,\nu} \frac{\ln(Z^q(z, z^\prime) + R)}{4\pi} \,, \\
    \partial_{zz^\prime} g_B^{q,\nu}(\mathbf{r}, \mathbf{r}^{\prime}) &= - \tilde{T}_B^{q,\nu} \frac{1}{4\pi R} \,, \\
    g_{B,s}^{q,\nu}(\mathbf{r}, \mathbf{r}^{\prime}) &= \tilde{T}_B^{q,\nu} \frac{1}{4\pi R} \,, \\
    \partial_\rho g_B^{q,\nu}(\mathbf{r}, \mathbf{r}^{\prime}) &= - \tilde{T}_B^{q,\nu} \frac{R - Z^q(z, z^\prime)}{4\pi \rho} \,, \\
    \partial_{\rho z} g_B^{q,\nu}(\mathbf{r}, \mathbf{r}^{\prime}) &= s_z \tilde{T}_B^{q,\nu} \frac{1 - Z^q(z, z^\prime)/R}{4\pi \rho} \,, \\
    \partial_{\rho z^\prime} g_B^{q,\nu}(\mathbf{r}, \mathbf{r}^{\prime}) &= -s_z \tilde{T}_B^{q,\nu} \frac{1 - Z^q(z, z^\prime)/R}{4\pi \rho} \,.
\end{align}
If the source and observation regions are separated by more than one interface ($|n - m| > 1$), $\tilde{T}_B^{q,\nu} = 0$, and these quasi-static terms naturally evaluate to zero.

\subsection{Tabulation-Interpolation Scheme} \label{subsec:tab_int}

Evaluating Sommerfeld integrals repeatedly during the matrix-filling phase imposes a prohibitive computational burden, often rendering the standard framework inefficient. To circumvent this bottleneck, we implement a spatial tabulation scheme tailored for the rapid and precise interpolation of these integrals. In practice, we precompute the smooth layered media Green's functions and their spatial derivatives, caching them on geometry-specific grids to significantly accelerate the solver's routine evaluations.

\begin{figure}[H]
    \centering
    \includegraphics[width=0.5\columnwidth]{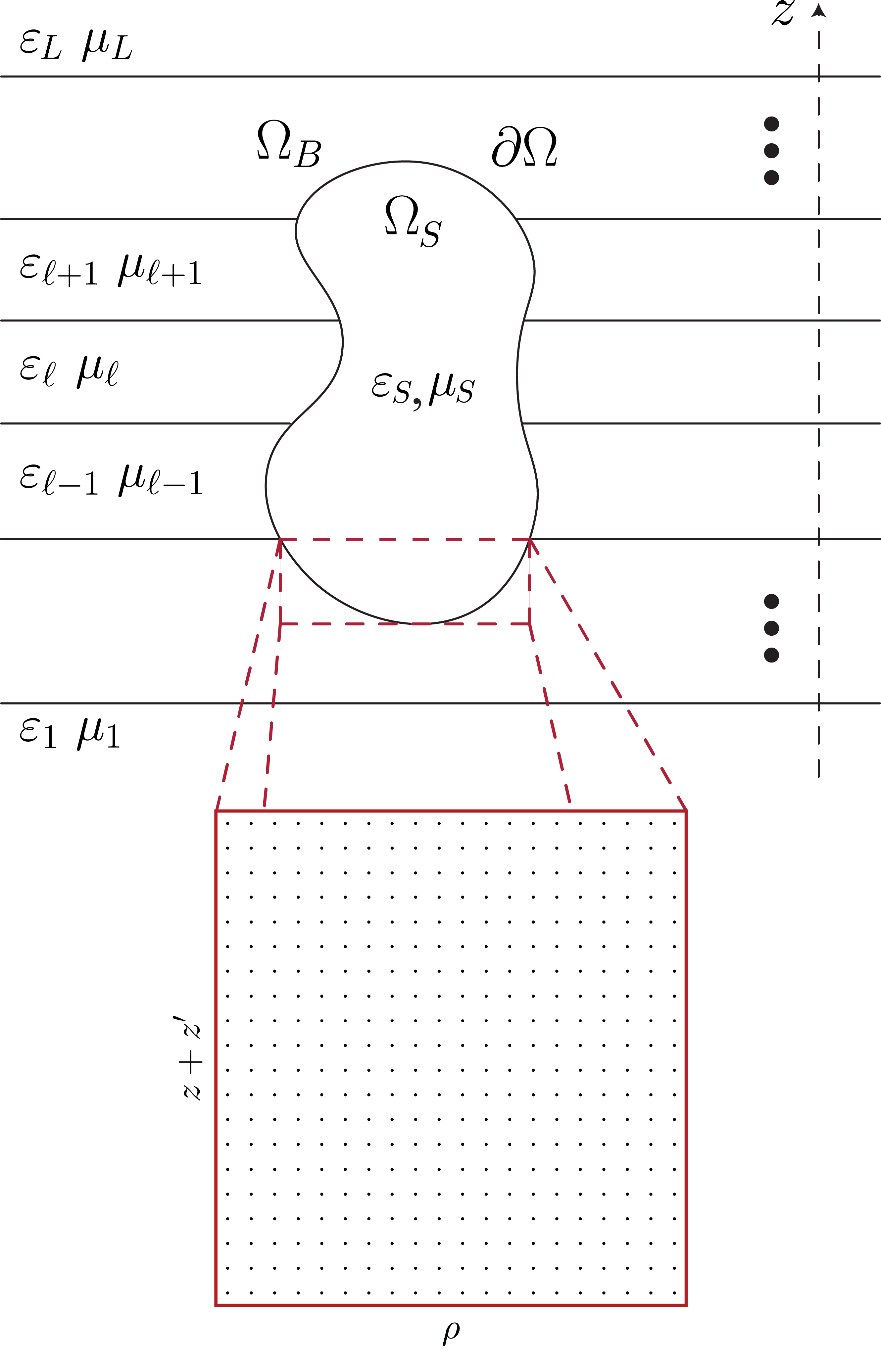}
    \caption{Two-dimensional tabulation grid for the intra-layer interactions within a bounded layer of the background. The ranges of $\rho$ and $z + z^\prime$, which are the arguments of $g_{B,+}^{\nu,R}(\rho,z+z^\prime)$, depend on the part of the scatterer's geometry and mesh that belongs to the layer under consideration.}
    \label{fig:tabulation}
\end{figure}

The required dimensionality of these discrete grids is dictated by the layer configuration. For the semi-infinite top and bottom layers, a single 2D grid $g_B^{\nu,R}(\rho,z+z^\prime)$ is sufficient. In contrast, bounded internal layers require two distinct 2D grids: $g_{B,+}^{\nu,R}(\rho,z+z^\prime)$ as shown in Fig.~\ref{fig:tabulation}, and $g_{B,-}^{\nu,R}(\rho,z-z^\prime)$. The spatial resolution for each grid dimension is dynamically assigned; hence, we employ a discretization step of $\lambda/10$, unless this step size yields fewer than 20 points across the given dimension, in which case a minimum of 20 points is enforced. Bicubic interpolation is employed to evaluate the points within these 2D domains. Furthermore, when the source and observation points reside in entirely different layers, a 3D grid $g_B^{\nu,R}(\rho,\, z,\, z^\prime)$ has to be generated. For these volumetric grids, we utilize a customized 3D interpolation approach: in-plane bicubic interpolation is applied to the two-dimensional slices, which is then coupled with Catmull–Rom cubic interpolation along the out-of-plane axis~\cite{Catmull1974}. Ultimately, this comprehensive interpolation framework drastically mitigates computation time without compromising the rigorous accuracy of the surface integrals. It also ensures that the numerical evaluation remains robust and stable, even within quasi-static dominated regimes. Finally, the complete Green's function is reconstructed by adding back the analytically calculated quasi-static terms after each interpolation.

\section{Practical Applications} \label{sec:examples}

To rigorously assess the capabilities and versatility of the proposed SIE framework, we investigate a diverse set of nanophotonic structures embedded in stratified backgrounds. The following applications illustrate the high accuracy and robust performance of this approach across different domains of modern optics, ranging from fundamental plasmonics to complex photonics engineering. Notably, all simulations were run with our open-source solver HELIOS~\cite{Helios}.

\subsection{Scattering of Surface Plasmon Polaritons} \label{subsec:spp}

\begin{figure}[H]
    \centering
    \includegraphics[width=0.65\columnwidth]{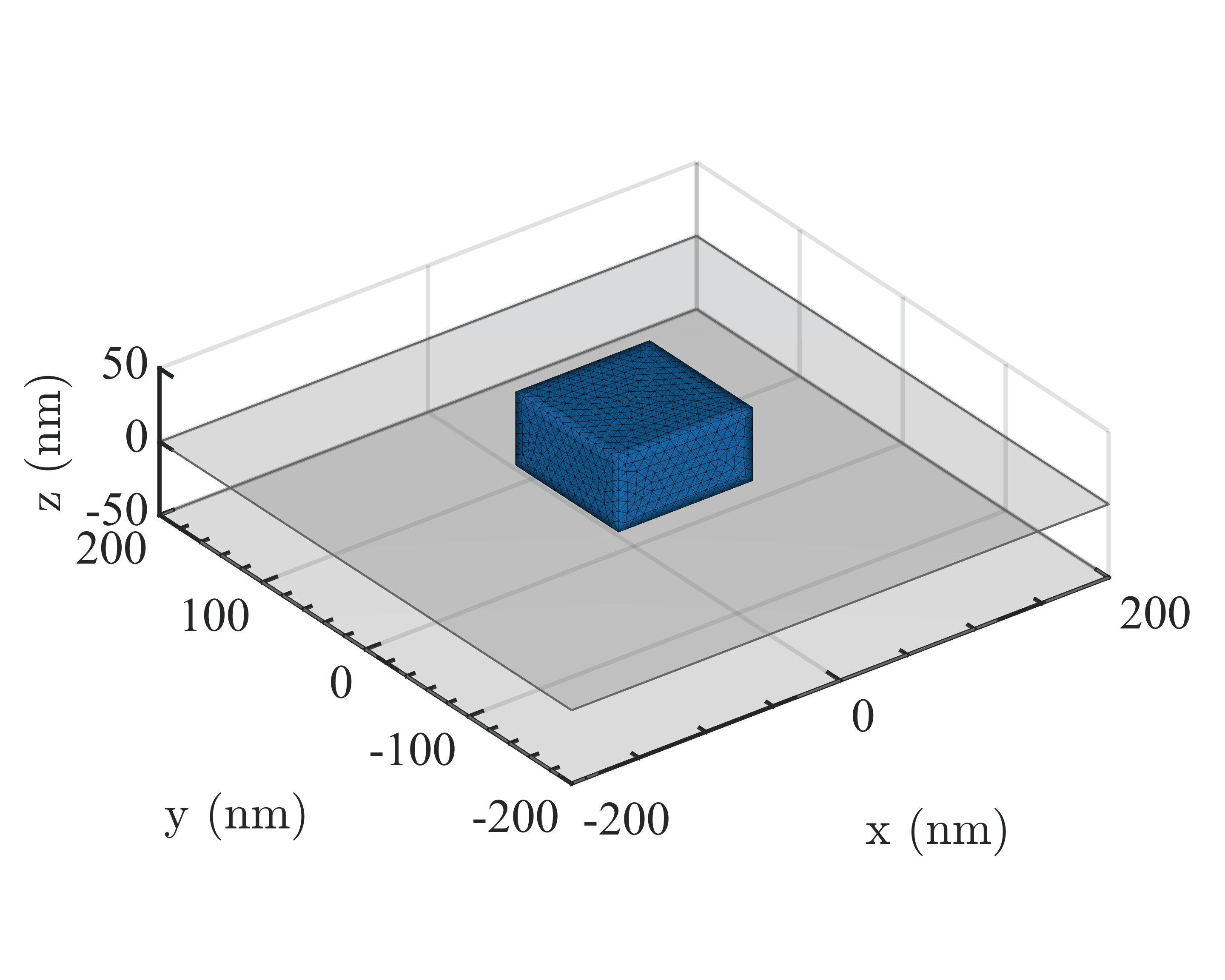}
    \caption{Triangular mesh of the rectangular glass protrusion. The materials of the stratified background are glass, Au, and air along the $+z$ direction. The lower interface between glass and Au lies at $z=-50$ nm, while the upper Au-air interface is located at $z = 0$ nm.}
    \label{fig:spp_mesh}
\end{figure}

The first example focuses on the accurate modeling of highly localized plasmonic fields, which can be used for example to control molecular fluorescence or Raman scattering~\cite{Zhang2009}. It represents a challenging task due to the sharp field gradients present at metal-dielectric interfaces. We consider a rectangular glass protrusion with dimensions of $100 \times 100 \times 50$ nm$^3$ positioned on a multi-layer substrate, as in Fig.~\ref{fig:spp_mesh}. The stratified environment consists of an upper semi-infinite air half-space, an Au thin film of 50 nm thickness characterized by a relative permittivity of $\varepsilon_r = -11.753+j1.2596$~\cite{Johnson1972}, and a semi-infinite glass lower half-space ($\varepsilon_r = 2.25$). Geometrically, the lower interface between glass and Au lies at $z = -50$ nm, while the upper Au-air boundary is located at $z = 0$ nm.

\begin{figure}[H]
    \centering
    \includegraphics[width=0.65\columnwidth]{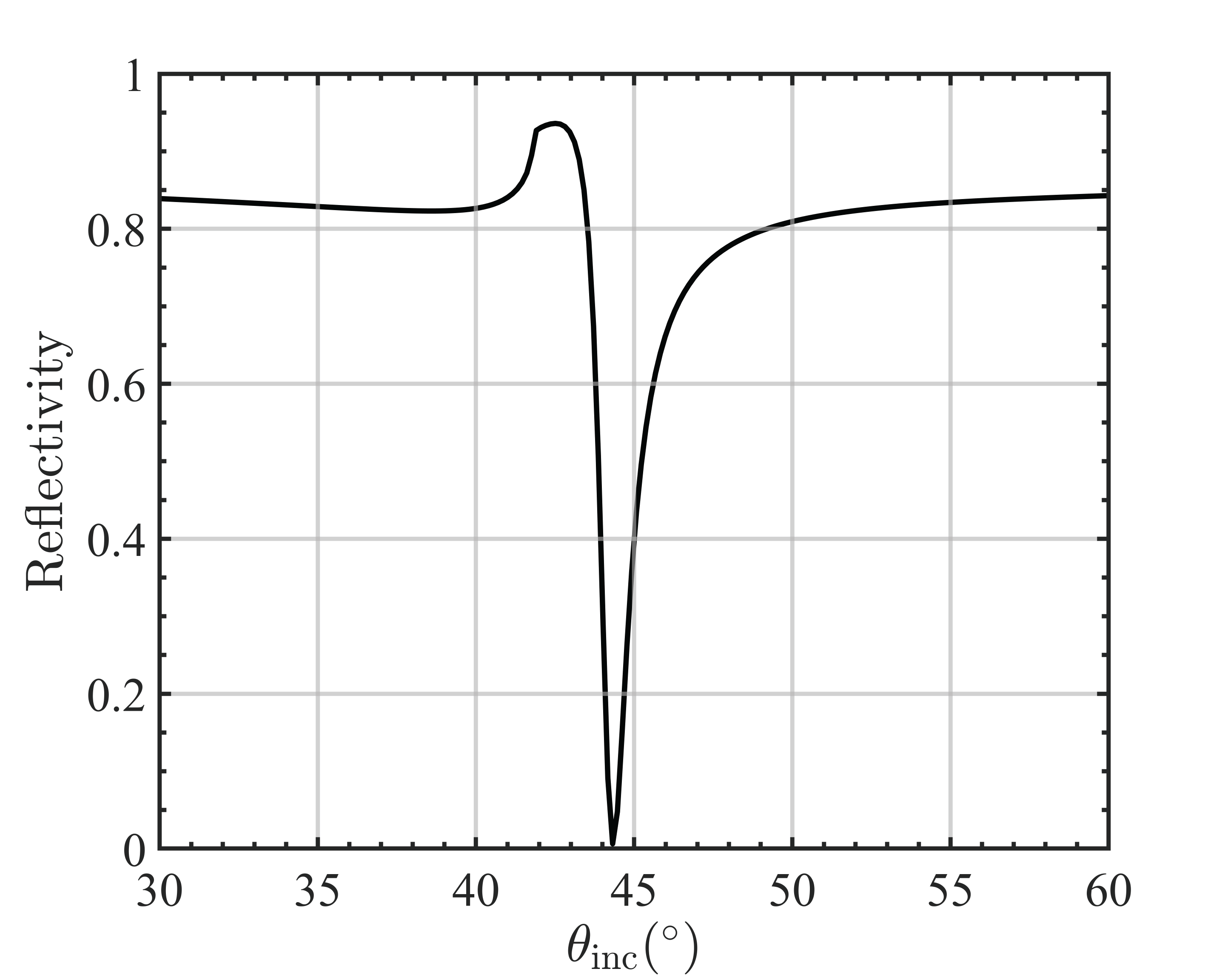}
    \caption{Plane wave impinging on a gold film on top of a glass substrate. The reflectivity in the glass substrate is shown as a function of the angle of incidence $\theta_\mathrm{inc}$. The plasmon resonance angle is $\theta_\mathrm{inc} = 44.32^\circ$.}
    \label{fig:spp_R}
\end{figure}

\begin{figure}[H]
    \centering
    \includegraphics[width=0.65\columnwidth]{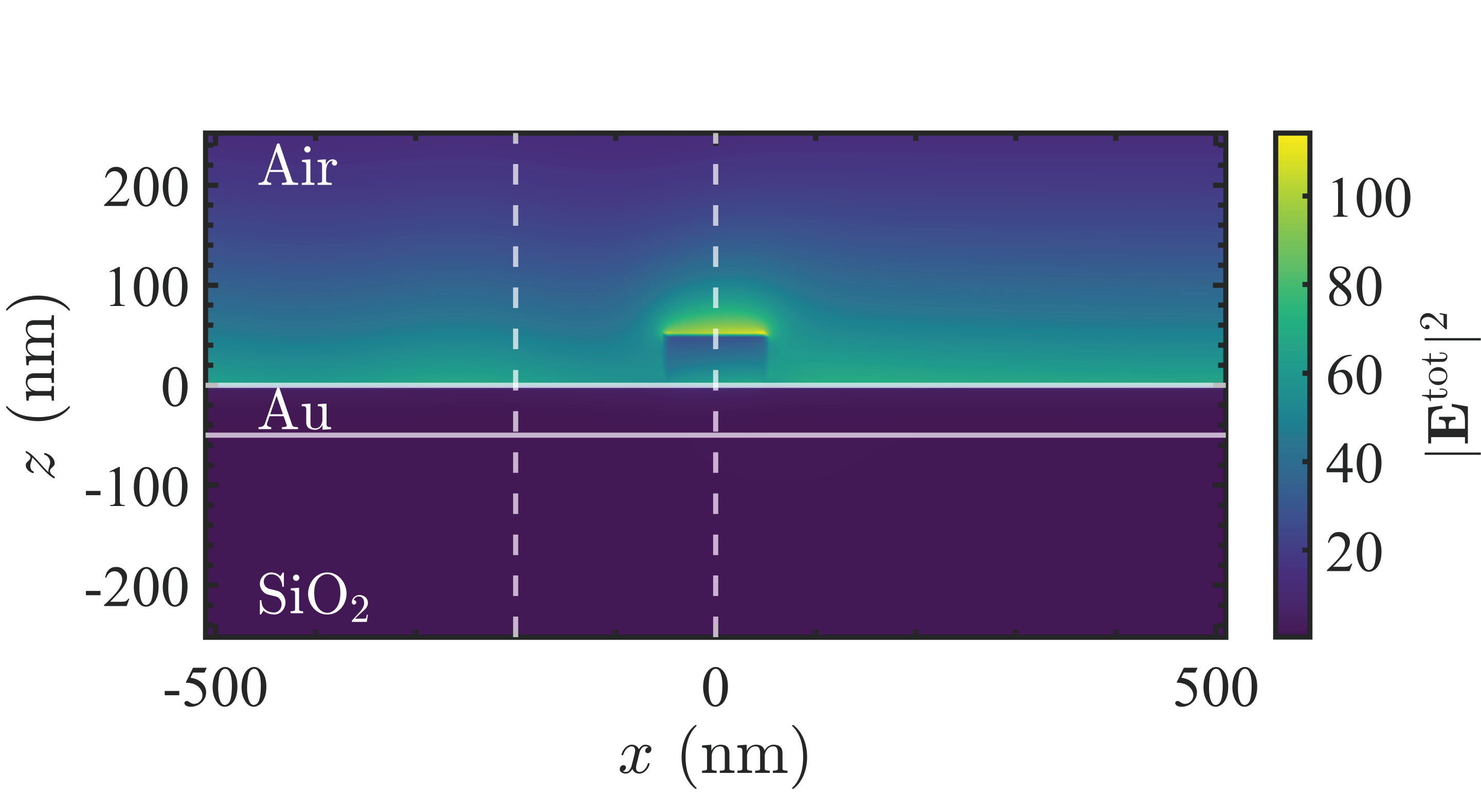}
    \caption{Electric near-field intensity for an incident plane wave that propagates inside glass towards $\theta_\mathrm{inc} = 44.32^\circ$ and is $p$-polarized.}
    \label{fig:spp_int}
\end{figure}

\begin{figure}[H]
    \centering
    \includegraphics[width=0.65\columnwidth]{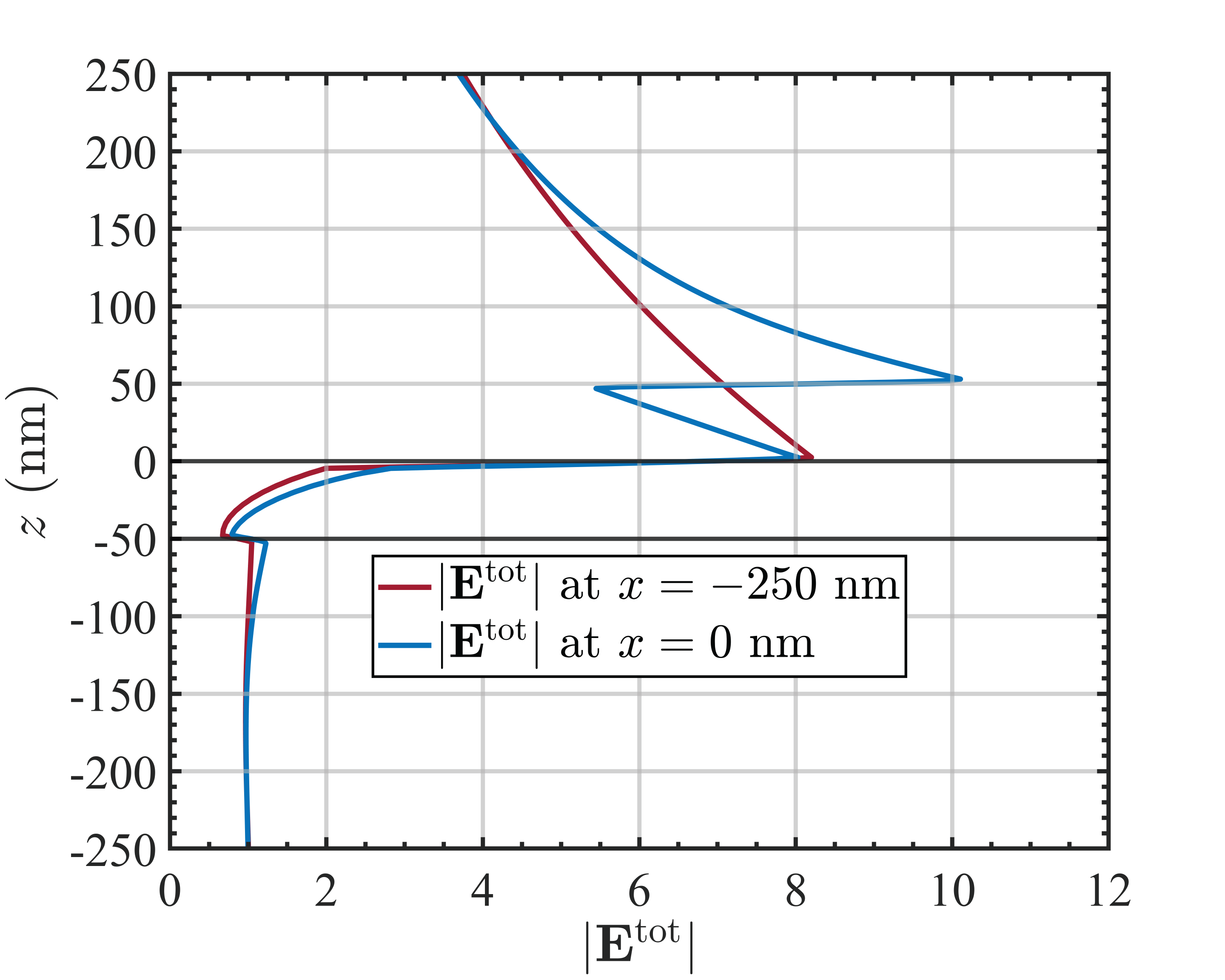}
    \caption{Vertical line profiles of the total electric field magnitude at $x=0$ nm (blue) and $x=-250$ nm (red).}
    \label{fig:spp_mag}
\end{figure}

To determine the surface plasmon polariton (SPP) resonance angle for this system at an operational vacuum wavelength of $\lambda = 633$ nm, we evaluate in Fig.~\ref{fig:spp_R} the reflectivity of the multi-layer structure as a function of the incidence angle $\theta_\mathrm{inc}$. The system is illuminated by a $p$-polarized plane wave propagating through the lower glass half-space towards the glass-Au interface. The resulting angular spectrum exhibits a sharp and profound minimum at exactly $\theta_\mathrm{inc} = 44.32^\circ$. This dramatic drop is indicative of a SPP resonance, wherein the incident electromagnetic energy is optimally coupled into a bound surface mode.
The corresponding near-field distribution, represented by the total electric field intensity $\vert\mathbf{E}^\mathrm{{tot}}\vert^2$ in Fig.~\ref{fig:spp_int} (assuming an incident field amplitude of 1), illustrates the tightly localized electric field at the surface of the metal and the strong scattering of the SPP induced by the glass protrusion. To further validate the physical accuracy of the simulated fields, spatial profiles of the total electric field magnitude $\vert\mathbf{E}^\mathrm{{tot}}\vert$ are extracted along the $z$-axis at two distinct locations, i.e.~$x = 0$ nm and $x = -250$ nm. As shown in Fig.~\ref{fig:spp_mag}, these vertical line profiles explicitly demonstrate the decay of the SPP mode as it penetrates evanescently into both the air superstrate and the glass substrate. Finally, the effect of the scatterer is also highlighted with the blue line.

\begin{figure}[H]
    \centering
    \includegraphics[width=0.65\columnwidth]{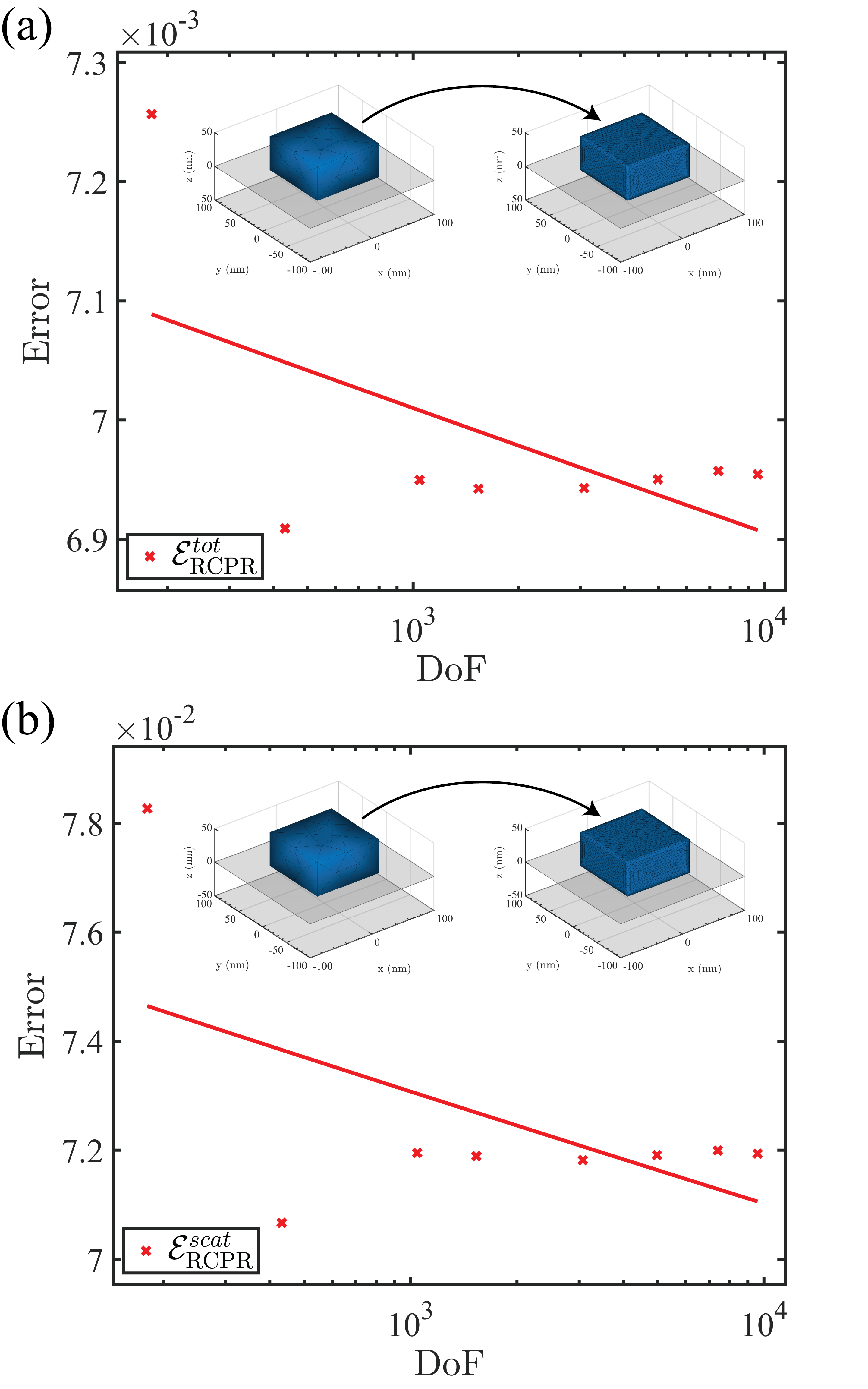}
    \caption{Lorentz reciprocity error criterion for eight different discretizations with $\text{DoF} \in \{180, 432, 1044, 1536, 3072, 4980, 7404, 9588\}$ considering the (a) total and (b) scattered electric fields. The solid lines are fits to the numerical data, while the most coarse and dense meshes are shown at the top of the figures.}
    \label{fig:spp_convergence}
\end{figure}

To quantitatively validate the numerical stability and accuracy of the solver, we employ a generalized error metric based on the Lorentz reciprocity criterion~\cite{Kiselev2025}. This criterion mandates that the scattering interactions between two distinct dipole sources remain invariant upon their exchange. Hence, we consider the illumination of two dipoles with magnitudes of arbitrary units $\mathbf{p}_1 = (2,-1, 3)$ and $\mathbf{p}_2 = (-1, 4, 2)$ located at $\mathbf{r}_1 = (-270, 140, 310)~\textrm{nm}$ and $\mathbf{r}_2 = (185, -95, 220)~\textrm{nm}$, respectively. In this work, a slight variation of the proposed error metric is used, which can be written as
\begin{equation}
    \mathcal{E}_{RCPR}^{c} = 2\frac{\left|\mathbf{E}^{c}_1\left(\mathbf{r}_2\right) \cdot \mathbf{p}_2\left(\mathbf{r}_2\right)-\mathbf{E}^{c}_2\left(\mathbf{r}_1\right) \cdot \mathbf{p}_1\left(\mathbf{r}_1\right)\right|}{\left|\mathbf{E}^{c}_1\left(\mathbf{r}_2\right) \cdot \mathbf{p}_2\left(\mathbf{r}_2\right) + \mathbf{E}^{c}_2\left(\mathbf{r}_1\right) \cdot \mathbf{p}_1\left(\mathbf{r}_1\right)\right|}\,,
\end{equation}
where $c \in \{\textrm{inc}\,,\textrm{scat}\,,\textrm{tot}\}$ denotes the part of the electric field (incident, scattered, or total). Figure~\ref{fig:spp_convergence} demonstrates the reciprocity error for the total (Fig.~\ref{fig:spp_convergence}(a)) and scattered (Fig.~\ref{fig:spp_convergence}(b)) electric fields evaluated for eight distinct mesh densities, ranging from 180 to 9588 degrees of freedom (DoF). As evidenced by the linear fits to the numerical data points, the reciprocity error exhibits a monotonic decrease with increasing mesh refinement, clearly illustrating a robust, predictable convergence behavior for complex geometric boundaries where analytic reference solutions are fundamentally absent.

\subsection{Nanocube on a Metallic Mirror} \label{subsec:ncom}

\begin{figure}[H]
    \centering
    \includegraphics[width=0.65\columnwidth]{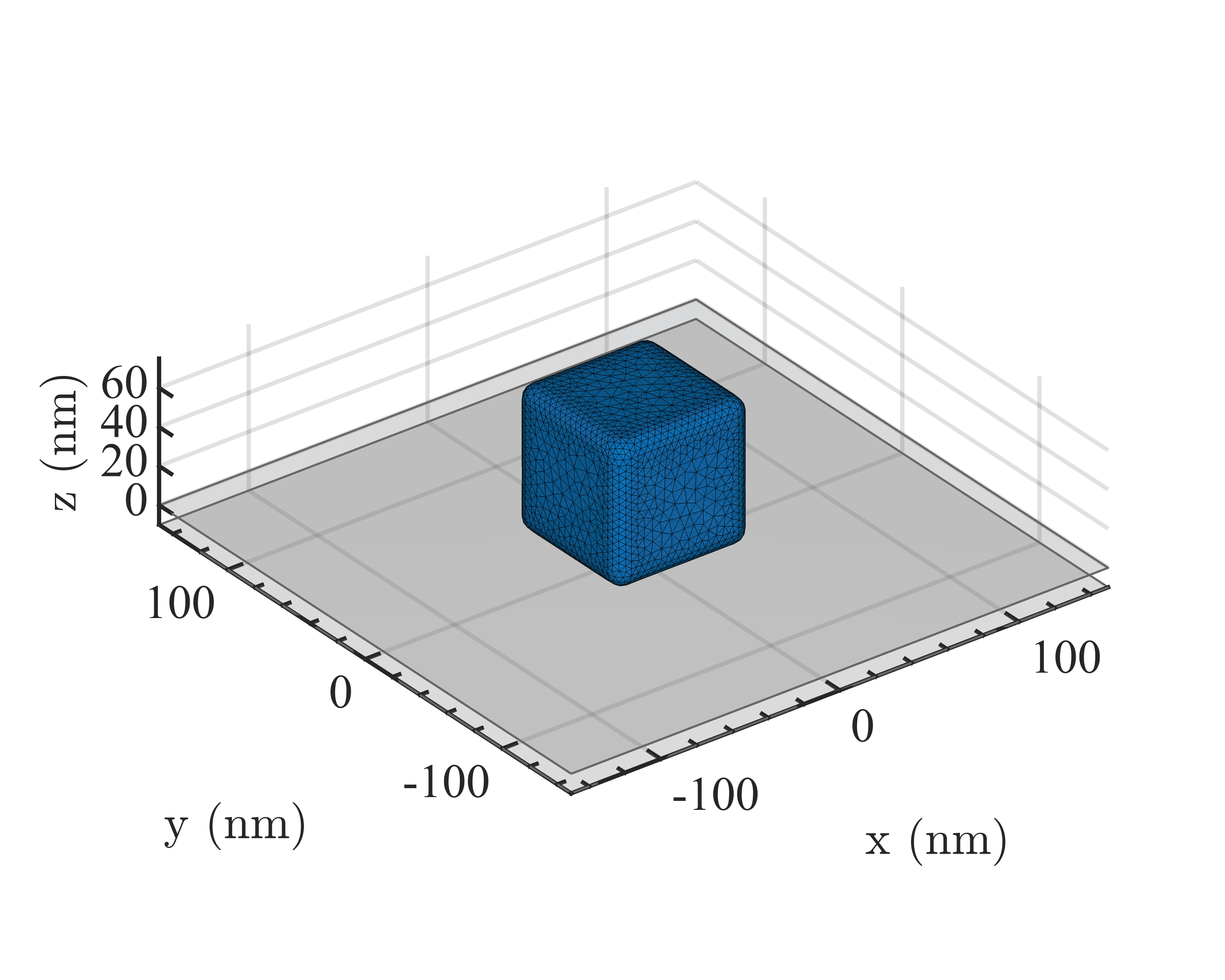}
    \caption{Triangular mesh for the Ag nanocube. The materials of the stratified background are Au, glass and air along the $+z$ direction. The lower interface between Au and glass lies at $z=-10$ nm, while the upper glass-air interface is located at $z = 0$ nm.}
    \label{fig:ncom_mesh}
\end{figure}

We next analyze the scattering properties of a single Ag nanocube situated on a layered substrate, a canonical geometry for gap-plasmon resonators~\cite{Baumberg2022}. The scatterer is a cube with a side length of 75 nm, featuring realistically rounded edges with a 7.5 nm radius of curvature~\cite{Kern2012}, as in Fig.~\ref{fig:ncom_mesh}. The stratified background consists of an upper semi-infinite air half-space, a thin glass spacer layer of 10 nm thickness ($\varepsilon_r = 2.25$), and a semi-infinite Au lower half-space. The lower interface separating the Au and glass lies at $z = -10$ nm, while the upper glass-air interface sits at $z = 0$ nm. The dispersive relative permittivities for both Ag and Au are adopted from the standard empirical data of~\cite{Johnson1972}.

\begin{figure}[H]
    \centering
    \includegraphics[width=0.65\columnwidth]{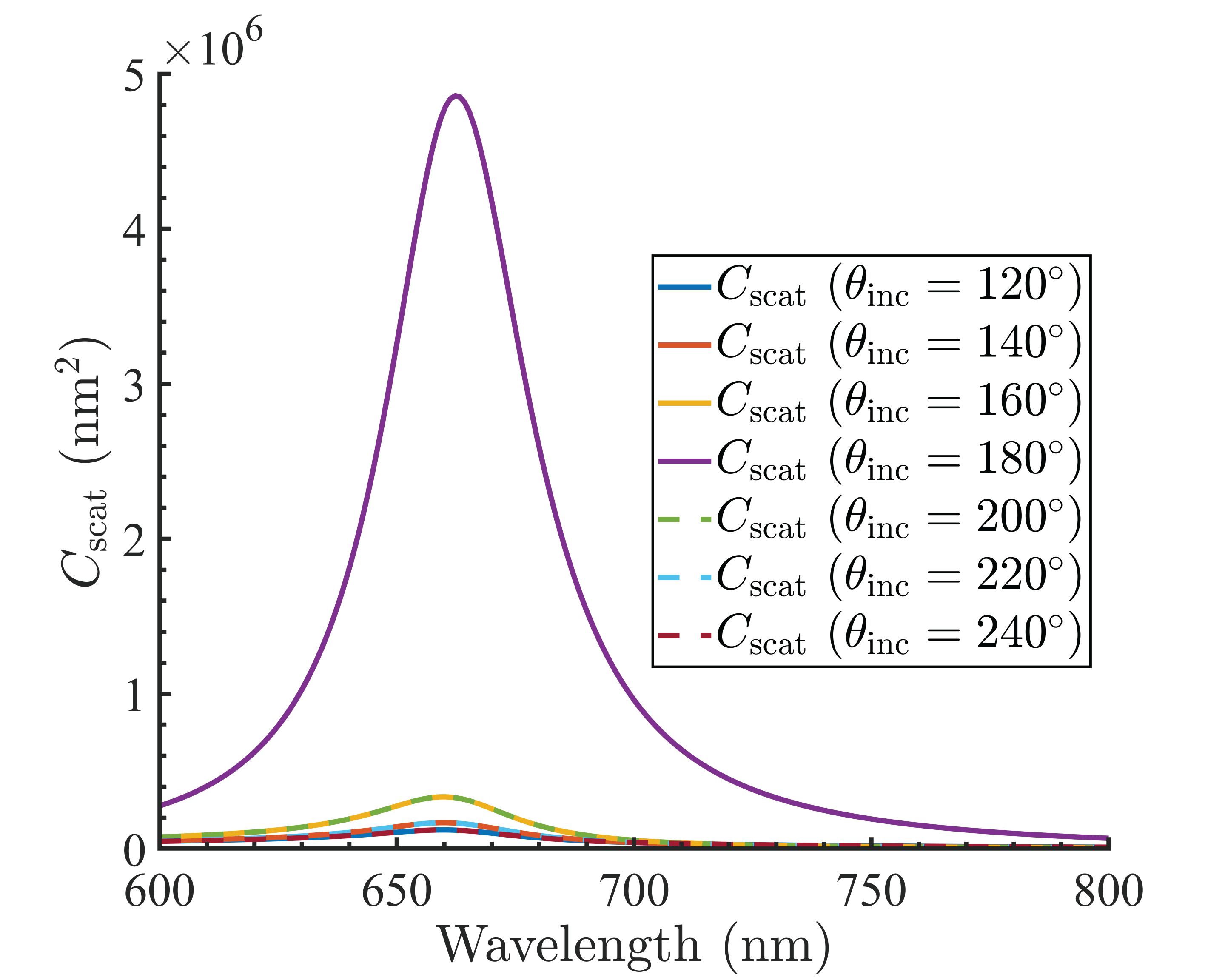}
    \caption{Scattering cross sections for different $p$-polarized incident plane waves propagating towards $\theta_\mathrm{inc} = \{120^\circ,\, 140^\circ,\, 160^\circ,\, 180^\circ,\, 200^\circ,\, 220^\circ,\, 240^\circ\}$.}
    \label{fig:ncom_scs}
\end{figure}

The scattering cross section $C_{\mathrm{scat}}$ is evaluated across the broad wavelength spectrum $\lambda \in [600,\,800]$ nm under $p$-polarized illumination. As depicted in Fig.~\ref{fig:ncom_scs}, the far-field optical response is heavily dependent on the angle of excitation $\theta_\mathrm{inc}$. The structure exhibits a highly sensitive and dominant resonant peak at approximately 660 nm, reaching its maximum amplitude when excited by a plane wave propagating at normal incidence towards the $-z$ direction ($\theta_\mathrm{inc} = 180^\circ$).

\begin{figure}[H]
    \centering
    \includegraphics[width=0.65\columnwidth]{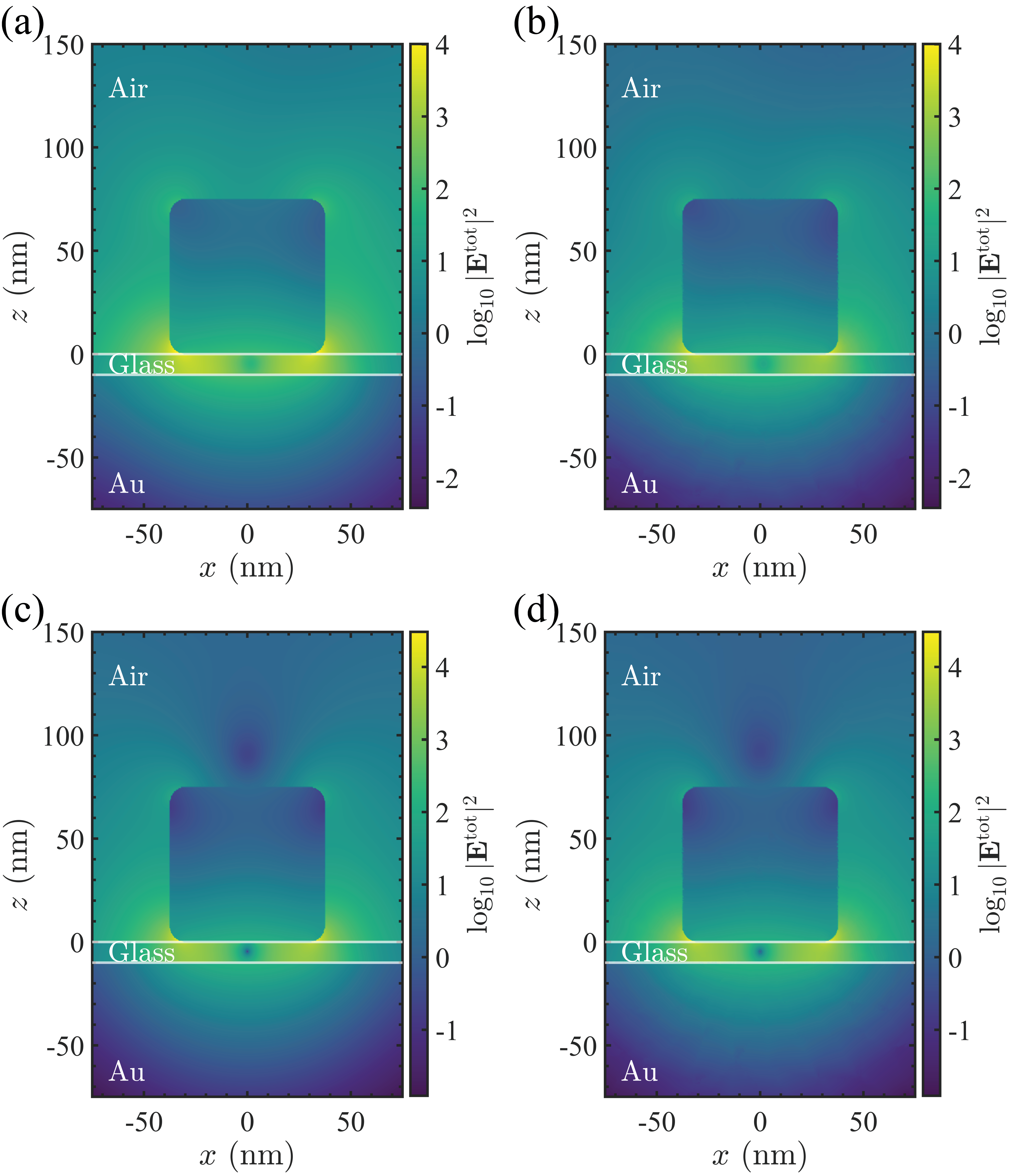}
    \caption{Electric near-field intensities in logarithmic scale for an incident plane wave that propagates in air towards (a, b) $\theta_\mathrm{inc} = 140^\circ$ and (c, d) $\theta_\mathrm{inc} = 180^\circ$. Panels (a) and (c) present the results of HELIOS while panels (b) and (d) depict the corresponding results of COMSOL. Both scenarios have a $p$-polarized plane wave of unit amplitude as illumination.}
    \label{fig:ncom_nf}
\end{figure}

To detail intricate near-field coupling between the primary scatterer and the underlying multi-layer stack, the total electric field intensity is mapped in logarithmic scale across the $y = 0$ plane, as shown in Fig.~\ref{fig:ncom_nf}. At the resonant wavelength of $\lambda = 660$ nm, the total electric field intensity profiles for $\theta_\mathrm{inc} = 140^\circ$ and $\theta_\mathrm{inc} = 180^\circ$, as depicted in Figs.~\ref{fig:ncom_nf}(a) and~\ref{fig:ncom_nf}(c) respectively, reveal intense gap-plasmon localization and strong confinement within the 10 nm dielectric spacer. As expected, two hotspots can be observed at the bottom edges of the nanocube.

To rigorously validate the accuracy of these results, the near-field distributions computed by HELIOS are directly compared with those obtained using the commercial FEM solver COMSOL Multiphysics. As demonstrated in Figs.~\ref{fig:ncom_nf}(b) and~\ref{fig:ncom_nf}(d), the COMSOL simulations for $\theta_\mathrm{inc} = 140^\circ$ and $\theta_\mathrm{inc} = 180^\circ$ yield identical field profiles. The excellent qualitative and quantitative agreement between the two numerical methods confirms the accuracy and reliability of our approach in capturing the highly confined, strongly enhanced fields within the nanogap.

Despite the near-field intensities appearing remarkably robust across both angles, the far-field scattering response exhibits a profound angular dependence. As illustrated by the scattering cross section spectra in Fig.~\ref{fig:ncom_scs}, the structure scatters immensely at normal incidence, peaking at nearly $5 \times 10^6$ nm$^2$ around $\lambda = 660$ nm. However, under oblique illumination (e.g.~$\theta_\mathrm{inc} = 140^\circ$), the scattering cross section collapses by more than an order of magnitude. These immense variations in $C_{\mathrm{scat}}$, despite the strong near-field enhancements for all illuminations, can be attributed to two primary factors. 

First, the scattering cross section for a particle embedded in a multilayered substrate medium is evaluated in HELIOS via a surface integral of the scattered Poynting vector over the scatterer's boundary $\partial \Omega_S$, as follows
\begin{equation}
    C_{\mathrm{scat}} = \iint_{\partial \Omega_S} \frac{\hat{\mathbf{n}}_S \cdot \mathbf{S}^{\mathrm{scat}}}{|\mathbf{S}^{\mathrm{inc}}|} \, dS = \iint_{\partial \Omega_S} \frac{\hat{\mathbf{n}}_S \cdot \Re\left[\mathbf{E}^{\mathrm{scat}} \times \left(\mathbf{H}^{\mathrm{scat}}\right)^\ast \right]}{2 \, |\mathbf{S}^{\mathrm{inc}}|}dS \,,
\end{equation}
where $\hat{\mathbf{n}}_S$ denotes the outward unit normal vector on the scatterer's surface, and $\mathbf{E}^{\mathrm{scat}} = \mathbf{E}^\mathrm{{tot}} - \mathbf{E}^{\mathrm{inc}}$ and $\mathbf{H}^{\mathrm{scat}} = \mathbf{H}^\mathrm{{tot}} - \mathbf{H}^{\mathrm{inc}}$ represent the scattered field components obtained by subtracting the layered background fields from the total computed solution. To correctly account for standing wave interference within the multilayered background, the normalization intensity $|\mathbf{S}^{\mathrm{inc}}|$ is evaluated locally.

Second, and fundamentally more significant, the mechanisms of excitation and subsequent radiation differ drastically depending on the incident angle. At normal incidence, the $p$-polarized plane wave presents a purely in-plane electric field that symmetrically excites the fundamental bright dipolar mode of the nanocube. This symmetric charge distribution possesses a massive net dipole moment, which couples efficiently to free space, radiating energy away as scattered light~\cite{Chikkaraddy2017}. Conversely, at oblique incidence, the incident wave carries both in-plane and out-of-plane ($z$-directed) electric field components. The broken symmetry of the excitation triggers higher-order, multi-polar, or dark modes~\cite{Zhang2011}. These asymmetric charge distributions suffer from far-field destructive interference, yielding a drastically reduced net radiating dipole moment. Ultimately, while the near-field elegantly captures the strong local field confinement trapped within the spacer, the far-field $C_\mathrm{scat}$ correctly reflects the structure's inability to efficiently radiate that trapped energy into free space under oblique excitation.

\subsection{Multi-Particle Interactions on a Dielectric Waveguide} \label{subsec:sph2}

\begin{figure}[H]
    \centering
    \includegraphics[width=0.65\columnwidth]{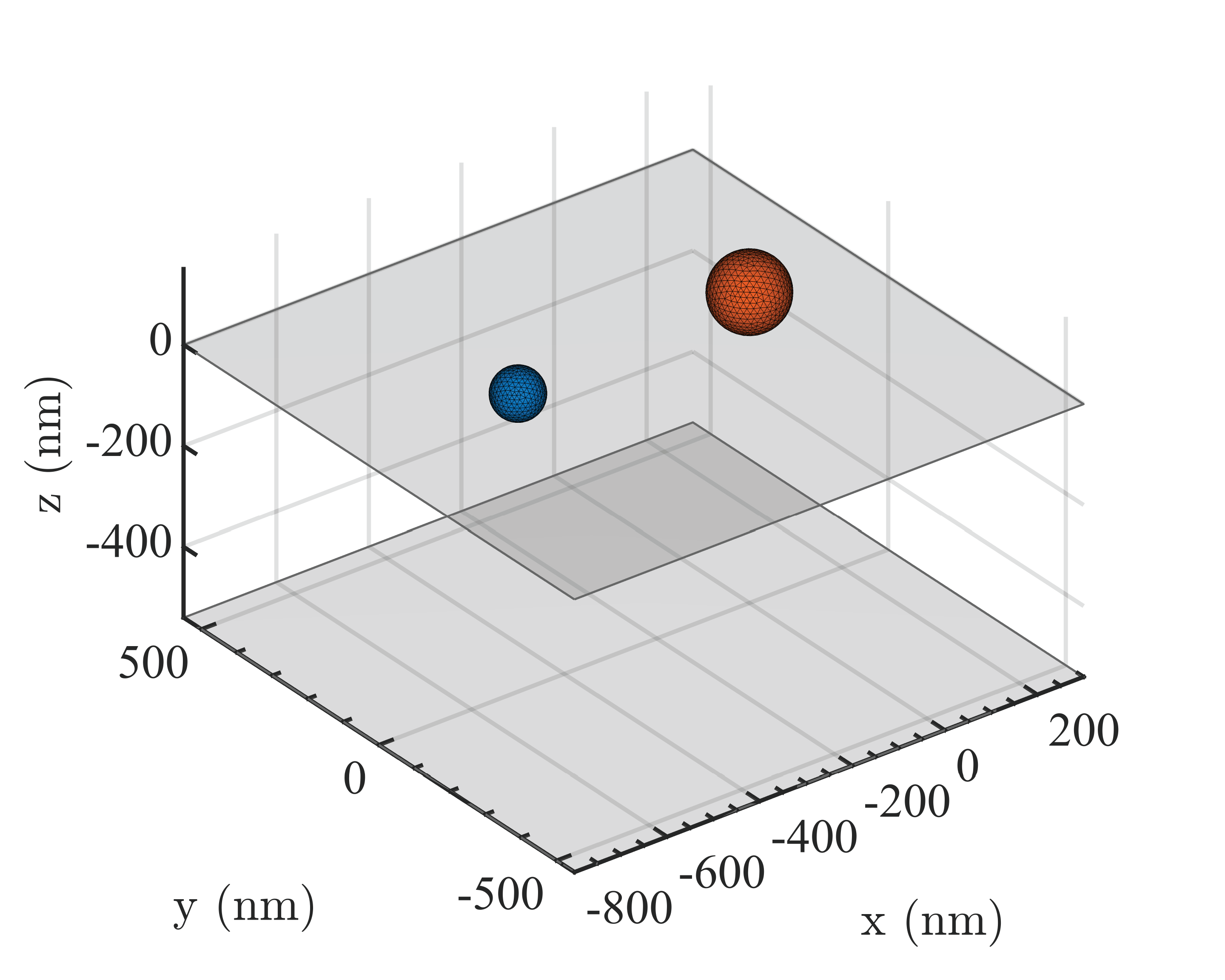}
    \caption{Triangular mesh for the Ag and Au spherical nanoparticles. The materials of the stratified background are air, glass and air along the $+z$ direction. The lower interface between air and glass lies at $z=-540$ nm, while the upper glass-air interface is located at $z = 0$ nm. The Ag sphere (blue) has radius $R_1 = 50$ nm, while the Au sphere (orange) has $R_2 = 75$ nm.}
    \label{fig:sph2_mesh}
\end{figure}

To demonstrate the formulation's inherent ability to handle multiple independent scatterers and robustly capture inter-layer wave coupling, we investigate a heterogeneous two-particle system situated above a dielectric waveguide of finite thickness, as shown in Fig.~\ref{fig:sph2_mesh}. The configuration features two distinct spherical nanoparticles: an Ag sphere with a radius of $R_1 = 50$ nm and an Au sphere with a radius of $R_2 = 75$ nm. The layered background geometry consists of an air superstrate, a 540 nm thick glass slab ($\varepsilon_r = 2.25$) that can act as a waveguide, and an air substrate. The lower boundary between the air and glass is positioned at $z = -540$ nm, while the upper glass-air interface lies at $z = 0$ nm.

\begin{figure}[H]
    \centering
    \includegraphics[width=0.65\columnwidth]{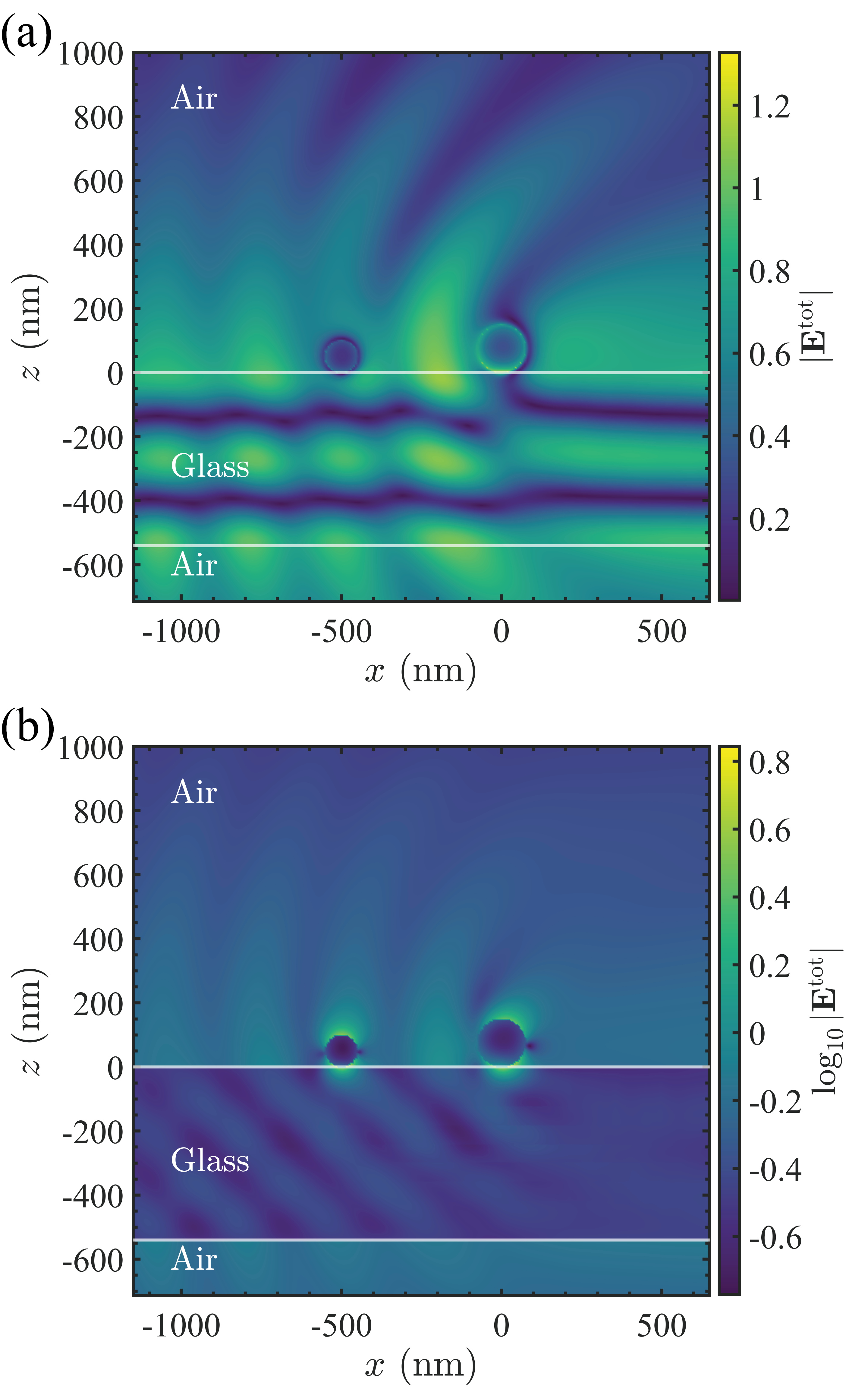}
    \caption{Electric near-field magnitudes for the (a) TE$_{2}$ and (b) TM$_{2}$ modes (in logarithmic scale for the latter) that propagate inside the waveguide and towards $+x$ at $\lambda = 580$ nm.}
    \label{fig:sph2_nf}
\end{figure}

In Fig.~\ref{fig:sph2_nf}, we analyze the complex inter-particle coupling and guided mode scattering at an operational wavelength of $\lambda = 580$ nm. By evaluating the near-field electric magnitudes inside the waveguide, we visualize the field interactions when the system is excited by the guided TE$_2$ and TM$_2$ modes propagating towards the $+x$ direction. The resulting spatial maps of Fig.~\ref{fig:sph2_nf} reveal highly structured interference fringes, highlighting how the intense localized fields scattered by the metallic spheres out-couple the guided modes supported by the thick glass slab into air and create standing waves between the particles, which are responsible for optical binding forces~\cite{Burns1989}.

It is worth noting that any optical mode supported by the background can be utilized as an excitation source. While this capability is illustrated in the present section through the use of the TE$_2$ and TM$_2$ waveguide modes, a dipolar source will be considered in the subsequent section. In the latter case, the source will act as a dipole embedded within the stratified background, and its corresponding fields can be computed via Green's tensor by using Eqs.~\eqref{eq:dyadic_G_layered}-\eqref{eq:scalar_g_TE_TM}.

\subsection{Spontaneous Emission and the Purcell Effect} \label{subsec:sph1}

\begin{figure}[H]
    \centering
    \includegraphics[width=0.65\columnwidth]{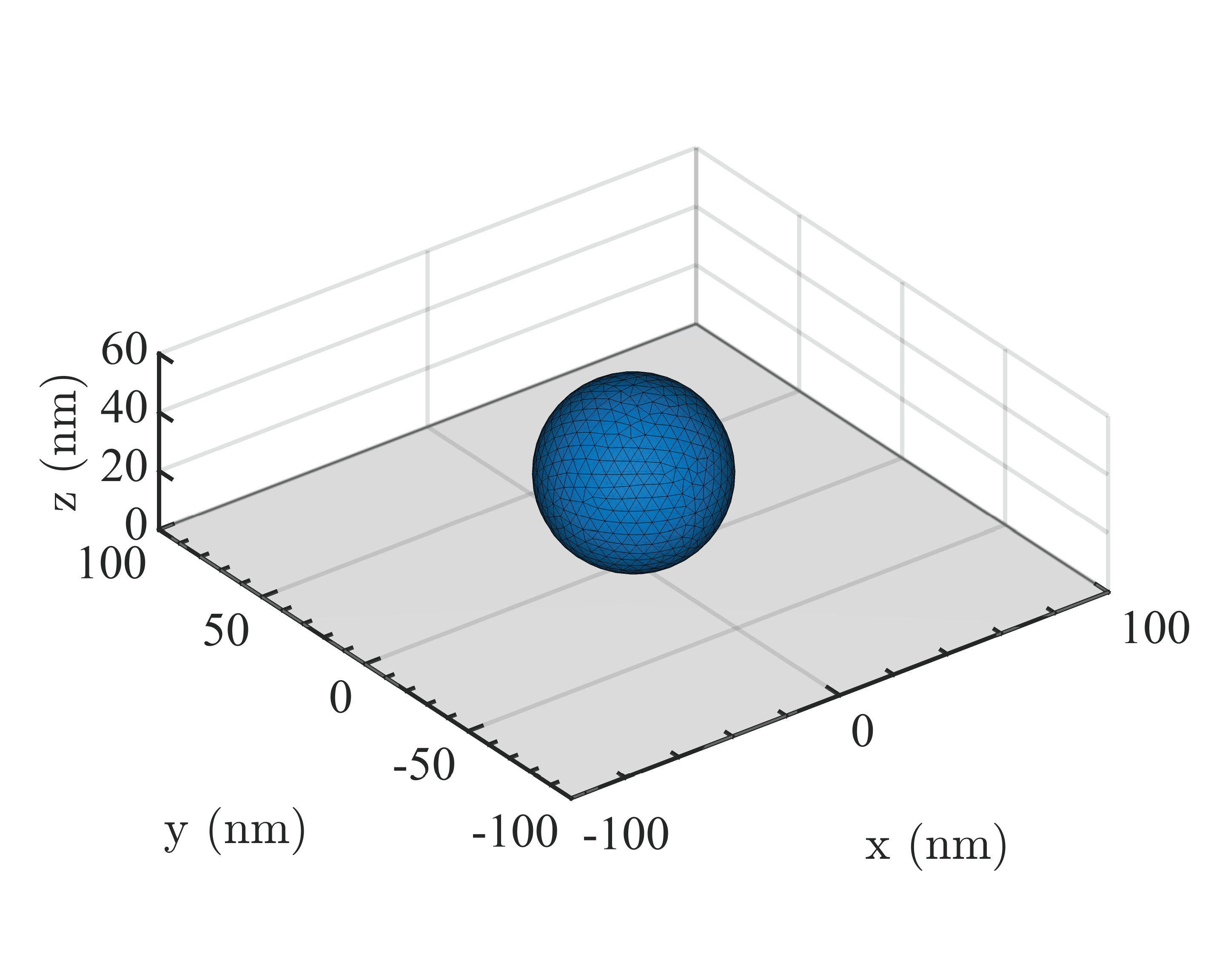}
    \caption{Triangular mesh for the Au spherical nanoparticle. The materials of the stratified background are aSi and air along the $+z$ direction. The interface lies at $z = 0$ nm. The sphere has a radius $R = 30$ nm.}
    \label{fig:sph1_mesh}
\end{figure}

The presented SIE framework is equally powerful for analyzing quantum emitter dynamics and mapping the local density of states (LDOS) in complex stratified environments. As depicted in Fig.~\ref{fig:sph1_mesh}, we consider a spherical Au nanoparticle with a radius of $R = 30$ nm placed on a uniform substrate. The background is divided by an interface at $z = 0$ nm, separating an amorphous silicon (aSi) lower half-space from the air superstrate. The material properties of aSi were adopted from~\cite{Pierce1972}.

\begin{figure}[H]
    \centering
    \includegraphics[width=0.65\columnwidth]{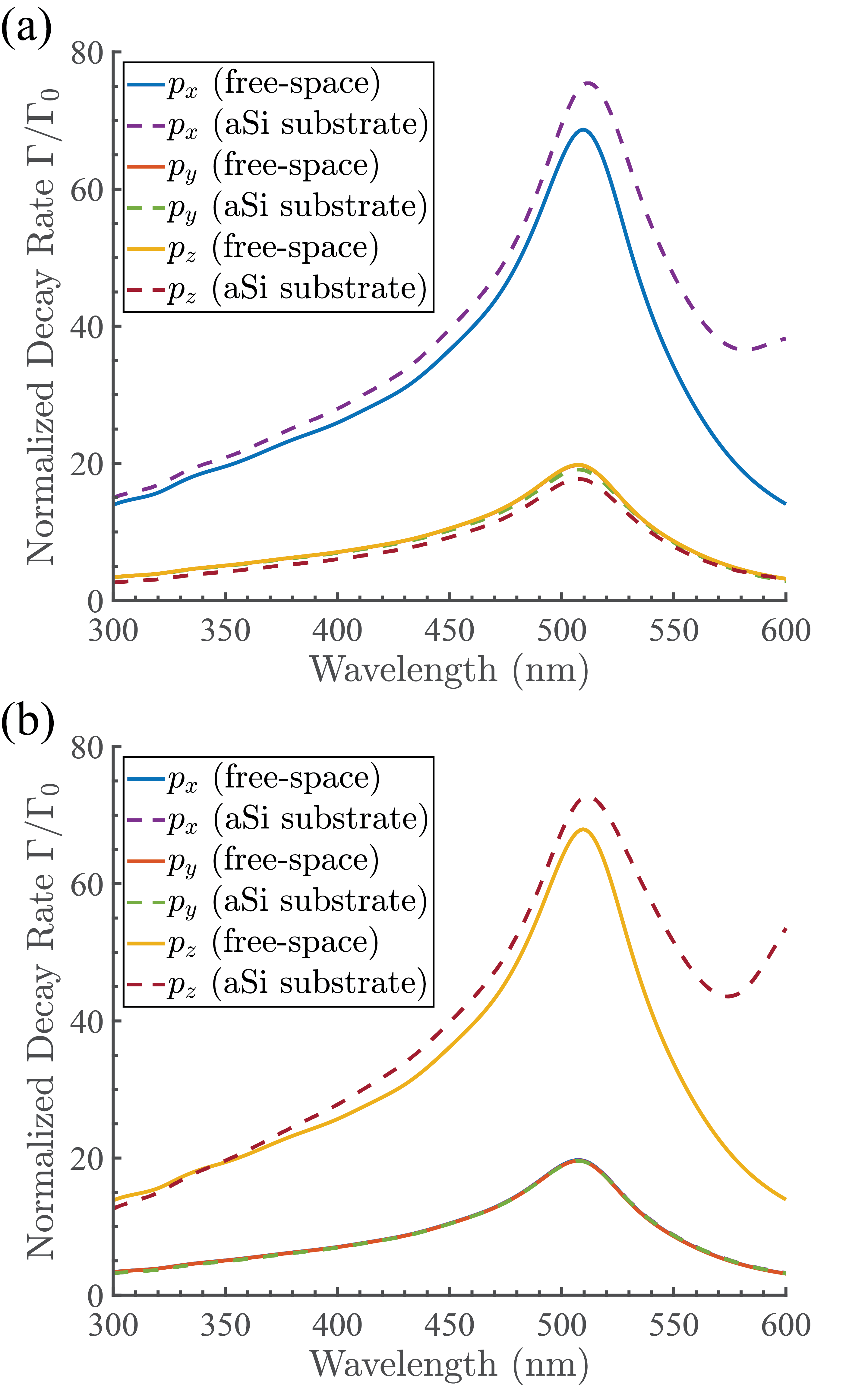}
    \caption{Normalized decay rates for a dipole illumination positioned 12 nm away from the sphere, and more specifically at (a) $(x_1,\,y_1,\,z_1) = (42,\,0,\,30)$ nm, and (b) $(x_2,\,y_2,\,z_2) = (0,\,0,\,72)$ nm. In each scenario, all three dipole orientations ($p_x,\,p_y,\,p_z$) are considered. The plots compare the emission enhancement of the sphere in a homogeneous free space environment (solid lines) against the case in which it is placed on an amorphous silicon substrate (dashed lines).}
    \label{fig:sph1_gamma}
\end{figure}

To characterize the Purcell effect, we calculate the normalized spontaneous emission decay rate $\Gamma/\Gamma_0$ for an idealized electric dipole emitter positioned precisely 12 nm away from the sphere's surface~\cite{Athanasiou2025}. In Fig.~\ref{fig:sph1_gamma}, we examine two specific spatial orientations: the dipole located laterally at $(x_1,\,y_1,\,z_1) = (42,\,0,\,30)$ nm, and positioned directly above the sphere at $(x_2,\,y_2,\,z_2) = (0,\,0,\,72)$ nm. In each scenario, the response for all three orthogonal dipole orientations ($p_x,\,p_y,\,p_z$) is computed across a wide emission wavelength spectrum $\lambda \in [300,\,600]$ nm. The spectral data contrast the baseline emission enhancement obtained in a homogeneous free space environment against the modified decay channels present when the system is placed on the high-index aSi substrate. These modifications enable precise control over light-matter interactions at the nanoscale. Consequently, such configurations are highly promising for the development of efficient single-photon sources for quantum information processing, as well as for optimizing surface-enhanced fluorescence in advanced biosensing applications.

\subsection{Finite Silicon Grating} \label{subsec:grating}

\begin{figure}[H]
    \centering
    \includegraphics[width=0.65\columnwidth]{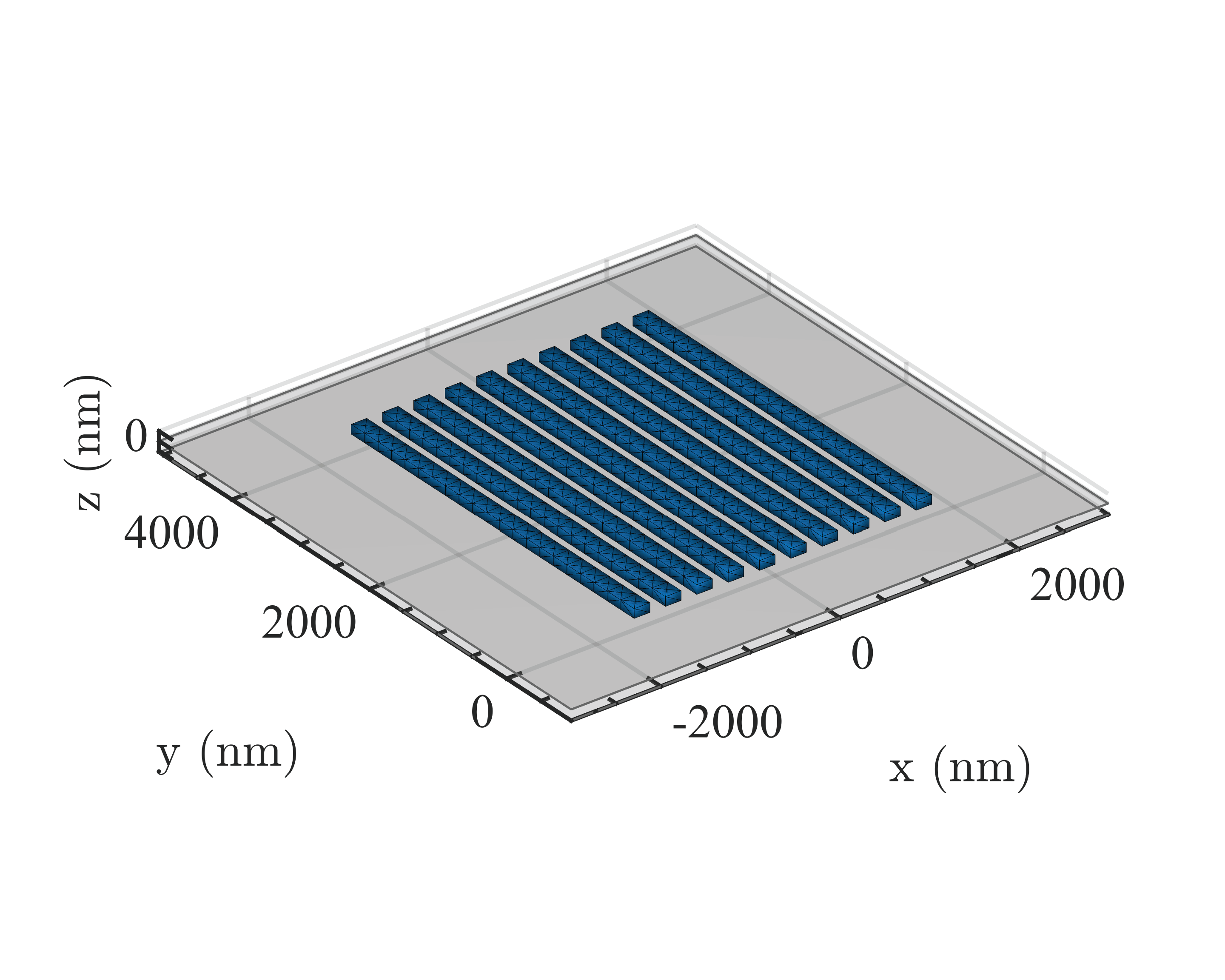}
    \caption{Triangular mesh for the finite silicon grating. The materials of the stratified background are glass, silicon, and air along the $+z$ direction. The lower interface between glass and silicon lies at $z=-115$ nm, while the upper silicon-air interface is located at $z = 0$ nm. The grating's rectangular ridges are $175 \times 6\lambda \times 100$ nm$^3$ with $\lambda = 687$ nm.}
    \label{fig:grating_mesh}
\end{figure}

Transitioning to a larger application, we evaluate the solver's capacity to handle extended periodic-like geometries by modeling a finite silicon nanophotonic grating~\cite{Lvque2006, Lvque2008}. The structure consists of discrete rectangular Si ridges (on a waveguide of the same material), each with dimensions of $175 \times 6\lambda \times 100$ nm$^3$, designed for an operational wavelength of $\lambda = 687$ nm. As shown in Fig.~\ref{fig:grating_mesh}, the finite array is embedded within a stratified platform composed of a glass lower half-space ($\varepsilon_r = 2.56$), a silicon waveguiding layer ($\varepsilon_r = 5.76$), and an air superstrate. The lower glass-silicon boundary sits at $z = -115$ nm, while the upper silicon-air interface is located at $z = 0$ nm.

\begin{figure}[H]
    \centering
    \includegraphics[width=0.65\columnwidth]{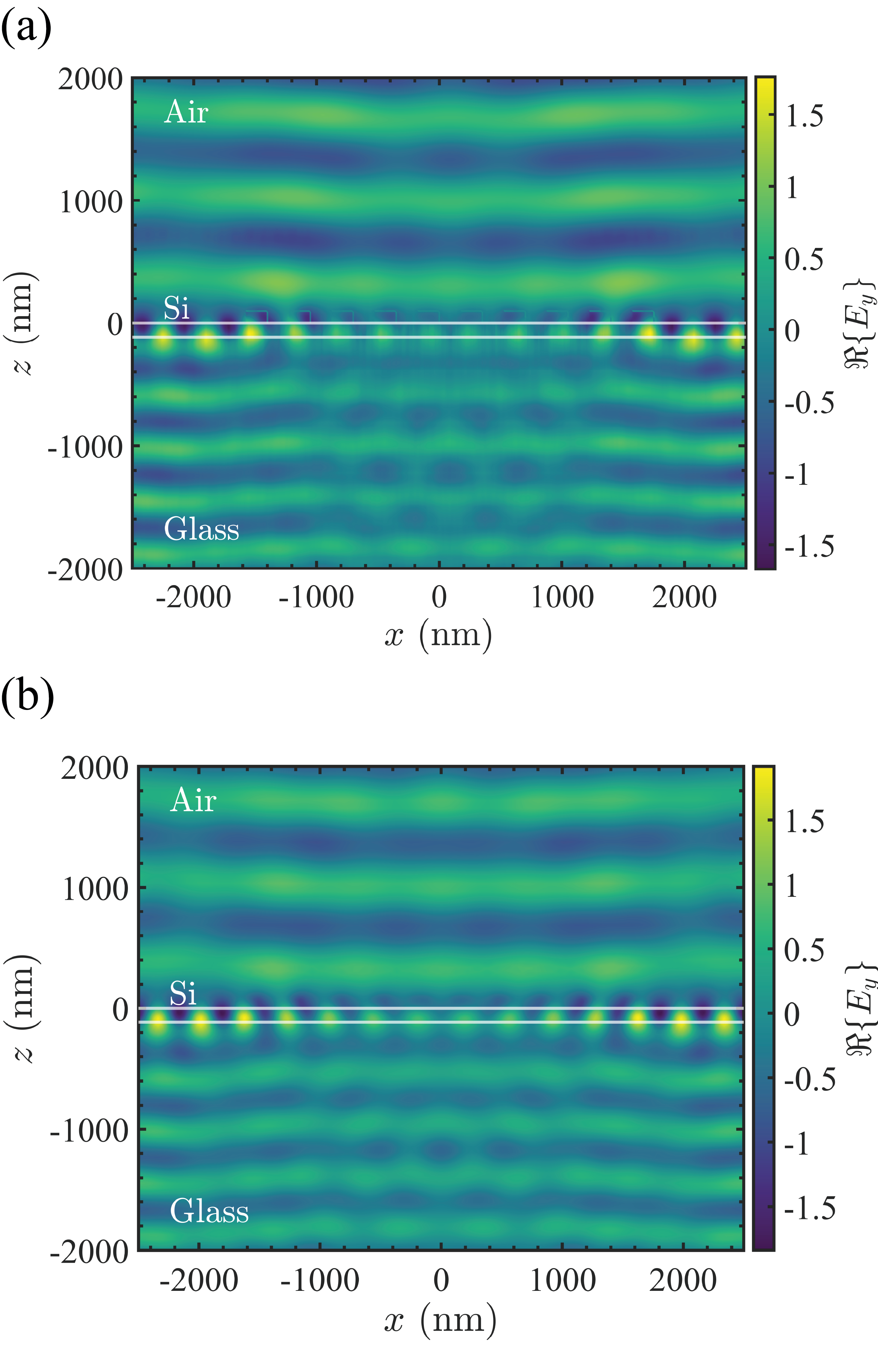}
    \caption{Real part of the electric near-field $y$ component with (a) HELIOS and (b) COMSOL. The structure is illuminated with a plane wave that propagates towards $-z$ and is polarized along the $y$-axis at $\lambda = 687$ nm.}
    \label{fig:grating_pw}
\end{figure}

\begin{figure}[H]
    \centering
    \includegraphics[width=0.65\columnwidth]{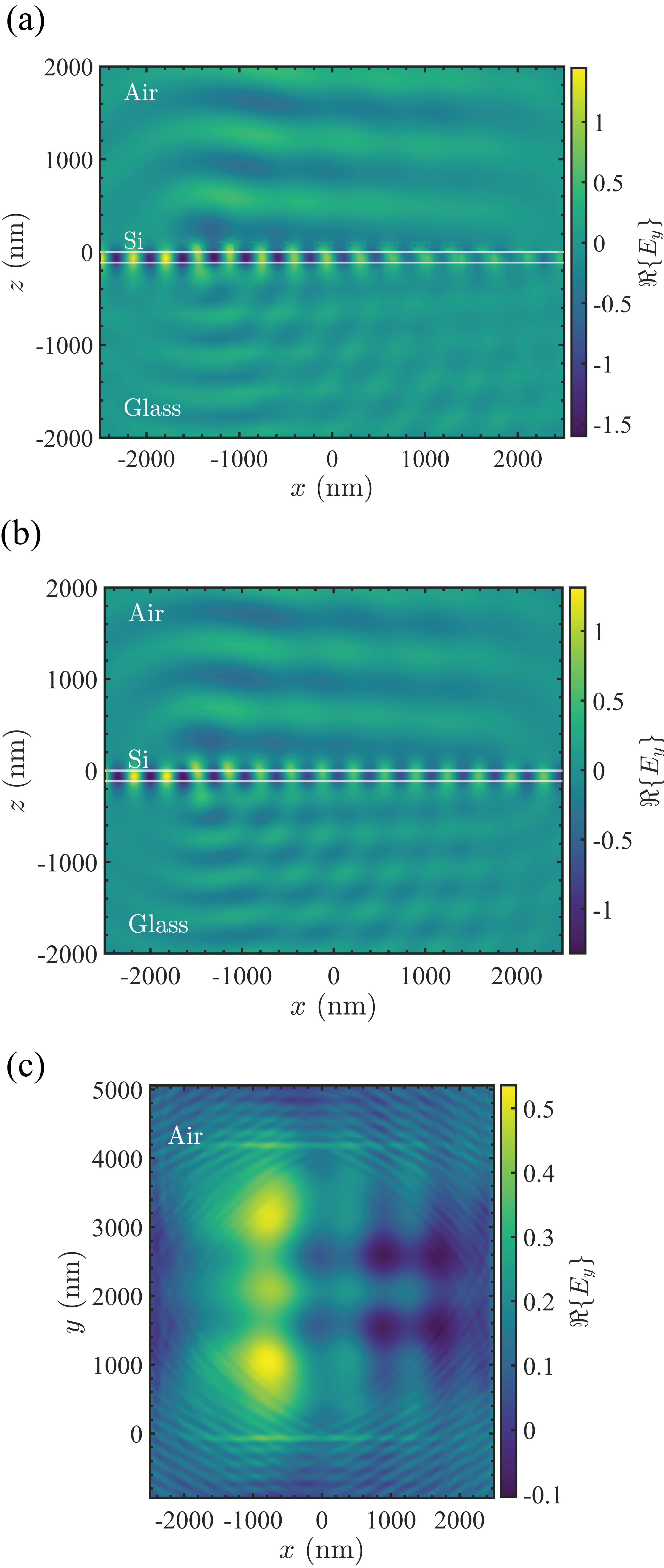}
    \caption{Real part of the electric near-field $y$ component in the $y=2060$ nm plane with (a) HELIOS and (b) COMSOL. In panel (c) the same quantity is illustrated in the $z=2000$ nm plane. The structure is excited at $\lambda = 687$ nm by the TE$_0$ waveguide mode that propagates towards $+x$.}
    \label{fig:grating_TE0}
\end{figure}

We investigate the near-field dynamics and the solver's accuracy under two distinct excitation schemes. Firstly, the structure is illuminated from above by a plane wave that propagates towards the $-z$ direction and is polarized along the $y$-axis at $\lambda = 687$ nm. Hence, as shown in Fig.~\ref{fig:grating_pw}(a), the real part of the electric field $y$-component (in the $y=2060$ nm plane) illustrates the coupling of light into the waveguide mediated by the silicon grating. For direct validation, the corresponding 2D problem is solved with COMSOL and presented in Fig.~\ref{fig:grating_pw}(b), demonstrating an identical agreement between the proposed solver and the commercial software. Secondly, the grating is excited by the fundamental TE$_0$ waveguide mode propagating towards the $+x$ direction. In Figs.~\ref{fig:grating_TE0}(a) and~\ref{fig:grating_TE0}(c), the resulting spatial field maps across the $y = 2060$ nm and $z = 2000$ nm planes detail the near-field interactions and mode out-coupling. The corresponding COMSOL result is presented in Fig.~\ref{fig:grating_TE0}(b), showing identical agreement with the HELIOS result in panel (a), thereby establishing the accuracy of this SIE formulation.

These visualizations highlight the drastically different optical responses dictated by the excitation source. More specifically, the plane wave generates symmetric standing wave patterns as light couples into the structure's fundamental mode, i.e.~TE$_0$. However, when the latter guided mode is used as the excitation, it produces a directional asymmetric radiation profile as the grating actively scatters the confined energy outward into the surrounding air and glass. Furthermore, the spatial map in Fig.~\ref{fig:grating_TE0}(c) captures the complex interference patterns that emerge due to the edge effects of the finite grating as the diffracted light propagates and structurally overlaps in the free space above the grating.

\subsection{Partially Embedded Deformed Nanoparticle} \label{subsec:melted_sphere}

In our final application, we demonstrate the capability to model complex, realistic plasmonic structures by simulating a partially embedded, deformed Au nanoparticle at a glass-air interface. Thermally annealed metallic nanostructures have gathered significant attention for ultra-sensitive localized surface plasmon resonance (LSPR) biosensing~\cite{Moirangthem2012}. Specifically, preparing gold thin films on glass via thermal annealing near the glass transition temperature leads to an ensemble of partially embedded nanoparticles.

\begin{figure}[H]
    \centering
    \includegraphics[width=0.65\columnwidth]{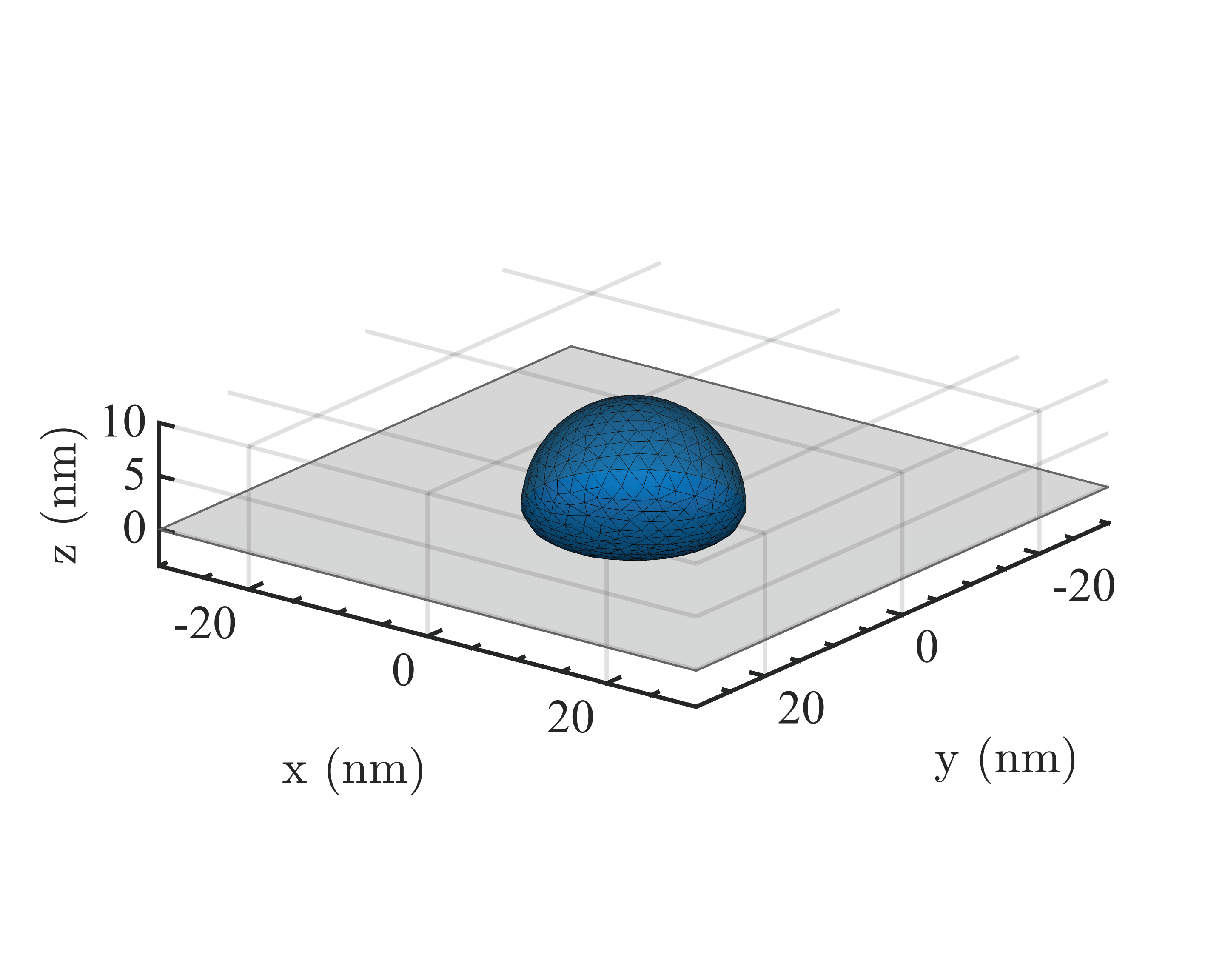}
    \caption{Triangular mesh for the Au deformed embedded nanoparticle. The materials of the stratified background are glass and air along the $+z$ direction. The interface lies at $z=0$ nm.}
    \label{fig:melted_sphere_mesh}
\end{figure}

As depicted by the surface mesh in Fig.~\ref{fig:melted_sphere_mesh}, the melted nanoparticle features an ellipsoidal bottom half that penetrates the glass substrate ($z < 0$), with a 20 nm diameter at the interface. The background stratification consists of a glass lower half-space and an air superstrate, with the planar interface lying precisely at $z=0$ nm. To evaluate the far-field optical response, we compute the absorption cross section $C_\mathrm{abs}$ for $p$-polarized plane waves incident from the air superstrate.

\begin{figure}[H]
    \centering
    \includegraphics[width=0.65\columnwidth]{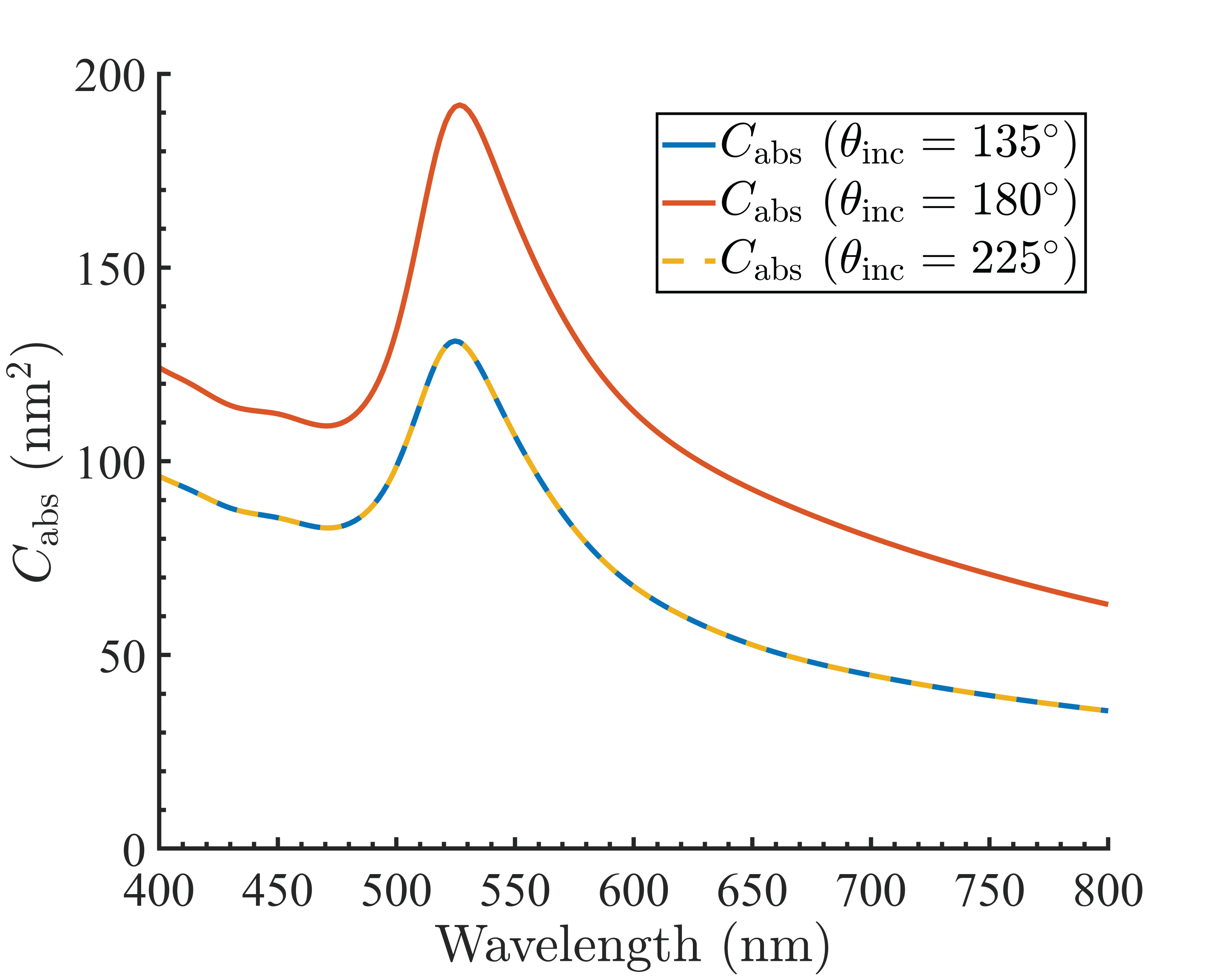}
    \caption{Absorption cross sections for different $p$-polarized incident plane waves propagating towards $\theta_\mathrm{inc} = \{135^\circ,\, 180^\circ,\, 225^\circ\}$.}
    \label{fig:melted_sphere_acs}
\end{figure}

Figure~\ref{fig:melted_sphere_acs} illustrates $C_\mathrm{abs}$ across the visible spectrum for three different angles of incidence $\theta_\mathrm{inc} = \{135^\circ,\, 180^\circ,\, 225^\circ\}$. Due to the geometric symmetry of the deformed nanoparticle with respect to the $x=0$ plane, the absorption spectra for oblique incidences at $135^\circ$ and $225^\circ$ overlap perfectly. Conversely, normal incidence from above ($\theta_\mathrm{inc} = 180^\circ$) yields a stronger response, peaking around $\lambda = 525$ nm. To demonstrate the physical origins of this plasmonic behavior and connect with experimental findings, we evaluate the total electric near-field magnitude $|\mathbf{E}^\mathrm{tot}|$ in the $xz$-plane at the aforementioned wavelength.

\begin{figure}[H]
    \centering
    \includegraphics[width=0.65\columnwidth]{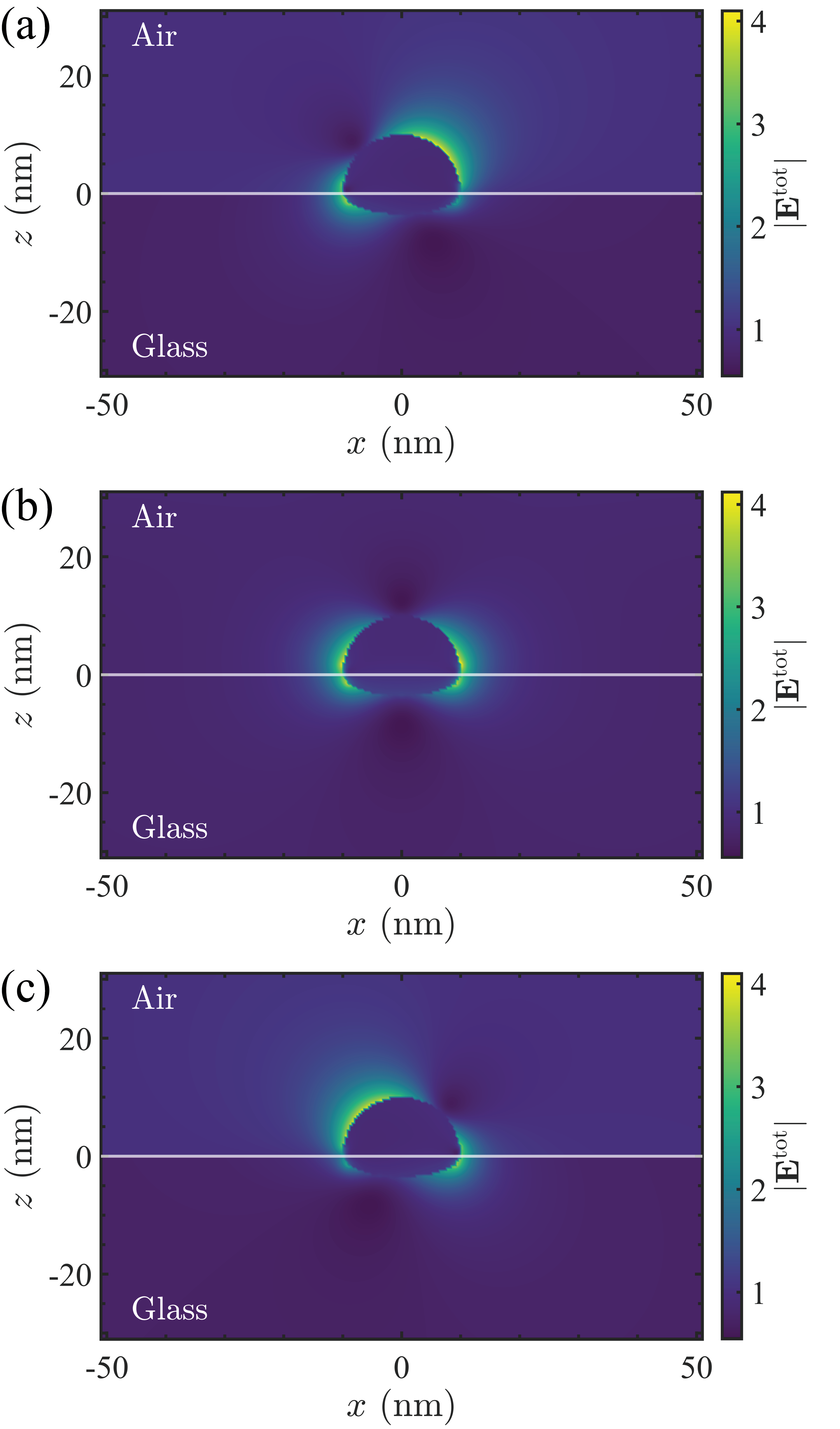}
    \caption{Electric near-field magnitudes for an incident plane wave that propagates in air towards (a) $\theta_\mathrm{inc} = 135^\circ$, (b) $\theta_\mathrm{inc} = 180^\circ$, and (c) $\theta_\mathrm{inc} = 225^\circ$. All scenarios have a $p$-polarized plane wave of unit amplitude as illumination at $\lambda = 525~\mathrm{nm}$.}
    \label{fig:melted_sphere_nf}
\end{figure}

As shown in Fig.~\ref{fig:melted_sphere_nf}, the near-field maps for $\theta_\mathrm{inc} = 135^\circ$ in panel (a) and $\theta_\mathrm{inc} = 225^\circ$ in panel (c) exhibit mirrored localizations of the electric field, showcasing the solver's rigorous handling of oblique excitation in stratified media. For normal incidence in panel (b), the localized surface plasmon mode is excited symmetrically. Crucially, the near-field maps reveal that the highest electric field enhancements are tightly confined near the contact line of the three different materials at the glass-air interface ($z=0$ nm). This agrees with the physical mechanisms outlined in~\cite{Moirangthem2012}; this work demonstrated that partially embedded nanoparticles benefit from the higher effective surrounding dielectric constant of the glass substrate. Hence, this geometry provides a larger optical contrast, yielding a localized electric field that is much stronger than that of nanoparticles completely exposed to air (while sitting on top of a glass substrate). By successfully modeling these intensely confined interface fields, our SIE method implementation for layered media proves to be a highly capable tool for evaluating and optimizing next-generation LSPR biosensors.

\section{Conclusion} \label{sec:conclusion}

The computational modeling framework presented in this manuscript addresses the significant numerical challenges associated with penetrable nanophotonic structures embedded in stratified backgrounds. By utilizing a matrix-friendly PMCHWT formulation alongside RWG basis functions, the developed SIE approach successfully mitigates the difficulties of evaluating highly oscillatory Sommerfeld integrals. The integration of adaptive contour evaluation techniques and accelerated tabulation-interpolation scheme guarantees both numerical stability and optimal computational efficiency. This comprehensive methodology has been successfully implemented within the open-source solver HELIOS~\cite{Helios}.

The broad capabilities and rigorous accuracy of this solver have been validated across a diverse range of experimentally-relevant optical applications. The framework effectively captures highly localized surface plasmon polaritons and gap-plasmons, as shown by the simulations of a glass protrusion on a gold thin film and a silver nanocube positioned over a metallic mirror. Furthermore, the formulation robustly resolves complex inter-particle wave coupling above a dielectric waveguide and accurately quantifies the Purcell effect for quantum emitters located near an aSi substrate. Finally, the analysis of a finite silicon grating confirms the solver's capacity to evaluate sizable structures and track near-field beam-shaping dynamics, while the modeling of a partially embedded deformed nanoparticle demonstrates its precision in resolving intensely confined localized surface plasmon resonances at complex material interfaces. Hence, this stable and accelerated SIE implementation provides an accurate and efficient computational foundation that can also be utilized for the inverse design and optimization of sophisticated nanophotonic devices, hybrid metasurfaces, and integrated optical sensors operating within multi-layered environments.


\begin{backmatter}

\bmsection{Funding}
This work was supported by the Swiss National Science Foundation (SNSF) under grant 200021\_212758.

\bmsection{Disclosures}
The authors declare no conflicts of interest.

\bmsection{Data availability}
Data underlying the results presented in this paper can be obtained by using the solver HELIOS. The input data for all simulations will be uploaded in the corresponding GitHub repository https://github.com/mavrikak/Helios.

\end{backmatter}


\bibliography{sample}

\end{document}